\documentclass[aps,pre,reprint,superscriptaddress,showkeys]{revtex4-2}
\usepackage{amsmath,amssymb,bm}
\usepackage{booktabs}
\usepackage{graphicx}
\usepackage[caption=false]{subfig}
\usepackage{enumitem}
\usepackage{tikz}
\usetikzlibrary{patterns}
\usepackage{placeins}
\usepackage{needspace}

\usepackage{multirow}
\usepackage{xurl}
\usepackage{xcolor}


\newcommand{\safeincludegraphics}[2][]{%
  \IfFileExists{#2}{\includegraphics[#1]{#2}}{%
    \fbox{\parbox{0.92\linewidth}{\centering Missing figure}}%
  }%
}

\begingroup\catcode`\%=12\relax

\gdef\figRollingReporterEighty{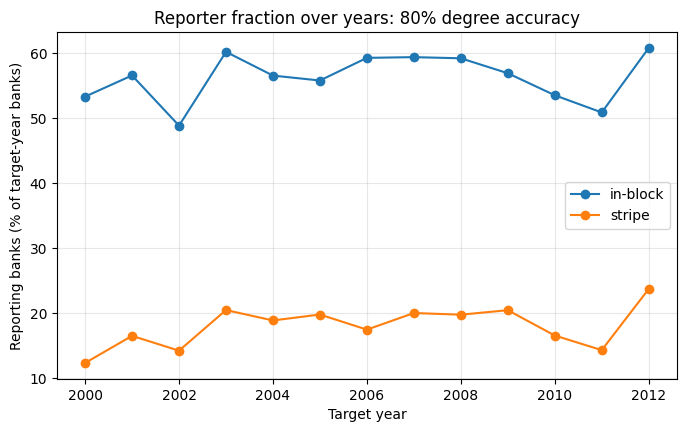}
\gdef\figRollingReporterNinety{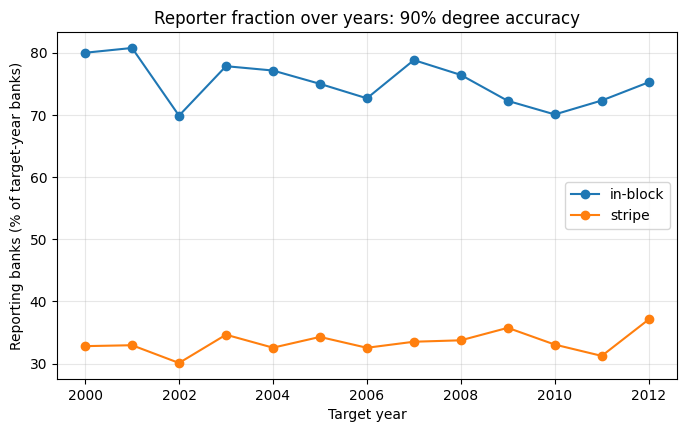}
\gdef\figRollingDyadEighty{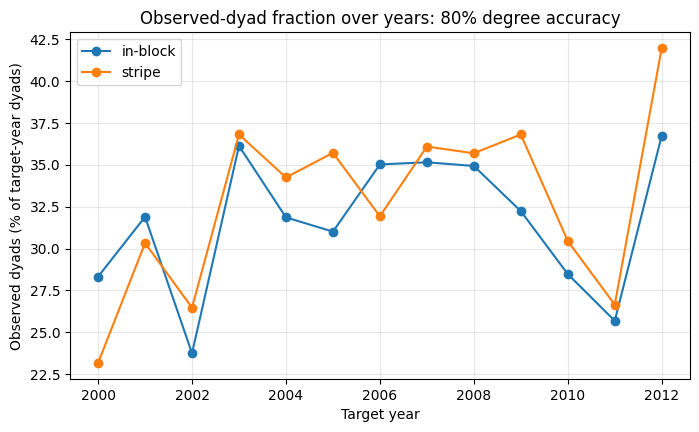}
\gdef\figRollingDyadNinety{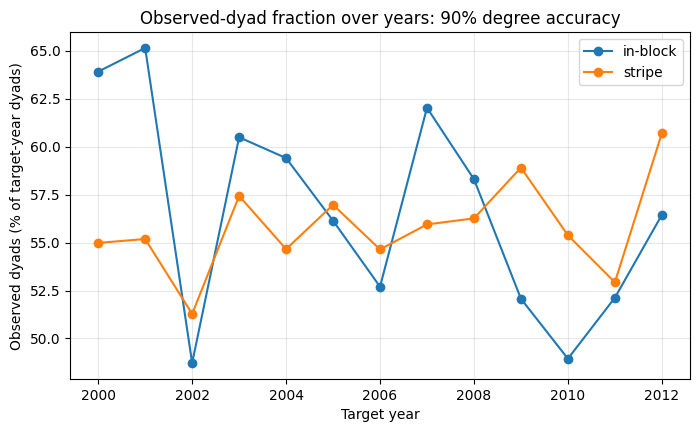}
\gdef\figRollingCarryEighty{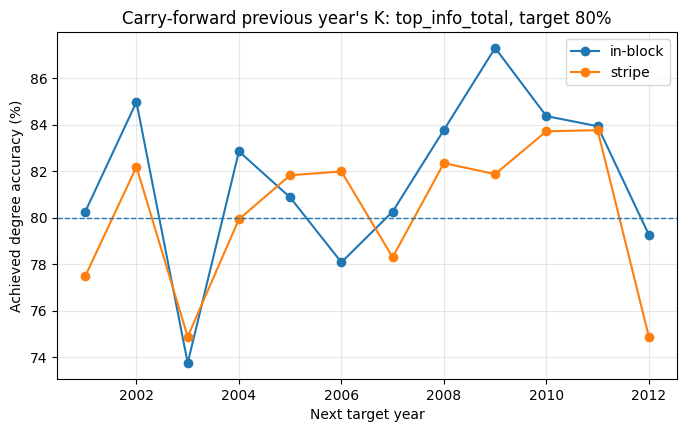}
\gdef\figRollingCarryNinety{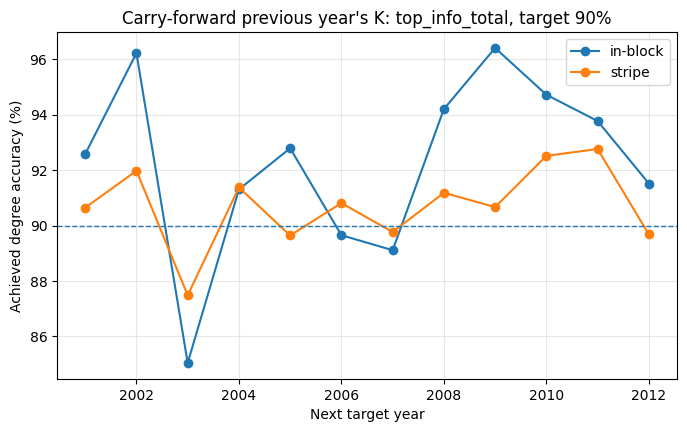}
\endgroup
\begin{document}

\title{Identifying maximally informative sets of reporting nodes for the reconstruction of complex financial networks}

\author{Minh Duc Duong}
\email{minhduc.duong@phd.unipi.it}
\affiliation{Department of Computer Science, University of Pisa, Pisa 56127, Italy}
\affiliation{IMT School for Advanced Studies Lucca, Lucca 55100, Italy}
\affiliation{Lorentz Institute for Theoretical Physics, Leiden University, Leiden 2333 CA, The Netherlands}

\author{Diego Garlaschelli}
\affiliation{IMT School for Advanced Studies Lucca, Lucca 55100, Italy}
\affiliation{Lorentz Institute for Theoretical Physics, Leiden University, Leiden 2333 CA, The Netherlands}

\begin{abstract}
Interbank networks are key propagators of risk and distress across complex financial systems. Supervisory authorities often infer financial interconnections without observing the complete matrix of bilateral exposures. We treat this missingness as an observation-design problem where regulators can choose which institutions should report. Reported dyads are retained exactly, while hidden dyads are imputed with a state-of-the-art directed fitness model. Our key focus is identifying an informative set of reporting banks by prioritizing them in terms of reconstruction informativeness, as measured by an appropriate Fisher metric. We compare in-block reporting, which observes only ties among reporting banks, with stripe reporting, which observes all incoming and outgoing ties incident to them. The policy target is operational total-degree accuracy, measuring replication of each bank's lending-plus-borrowing connectivity, in line with established empirical results about the importance of correctly imputing node degrees for network inference. In the 1999 e-MID benchmark, stripe reporting with total Fisher-information ranking reaches the 80\% and 90\% accuracy targets with 10 and 54 banks, whereas in-block reporting requires 61 and 143. At the 90\% target, the two designs observe nearly the same number of dyads, showing that stripe's advantage comes from distributing comparable evidence across complete incident rows and columns and thereby requiring fewer reporters. A rolling lagged-fitness experiment over 13 yearly transitions shows that the design remains effective with historical activity: policies calibrated to these targets deliver average next-year accuracies of 80.26\% and 90.71\%. These results support row-and-column reporting to reduce reporting coverage while preserving the directed degree profile.
\end{abstract}


\maketitle

\section{Introduction}
\label{sec:introduction}

Interbank markets are directed complex financial networks in which liquidity circulates among heterogeneous institutions. Their topology matters because lending relationships create channels for liquidity redistribution, counterparty dependence, and systemic-risk propagation. In practice, however, the bilateral adjacency matrix is rarely fully observed. Transactions can be confidential, costly to collect, or available only for selected institutions. This creates a partial-observation problem for a complex network: which banks should be observed, which dyads does each reporting protocol reveal, and how close is the operational reconstructed network to the true one?
This paper studies this reporting-design problem with a directed fitness model. A policy maker selects a subset of banks, observes the dyads implied by the reporting protocol, estimates one global density parameter, and imputes the hidden dyads. We ask three questions. How many banks are needed to reconstruct a target fraction of the true network according to an operational network metric? Which reporting protocol is more efficient? Which banks should be prioritized when lending and borrowing activity are asymmetric?
The paper makes five contributions. First, it formulates minimal reporting as a partial-observation design problem for directed financial networks. Second, it compares two protocols that reveal different matrix regions: we call ``in-block reporting'' the induced-subgraph protocol that observes dyads among reporting banks only, and ``stripe reporting'' the row--column protocol that observes all dyads incident to reporting banks. Third, it ranks banks using node-level Fisher-information scores derived from a directed fitness likelihood, with outgoing, incoming, and total components. The resulting criterion is not simply bank size: the most informative bank is the one whose incident dyads make the likelihood most sensitive to the global density parameter $g$. Fourth, it evaluates reporting policies through absolute operational degree-accuracy thresholds: the minimum number of banks needed to reach 80\% or 90\% accuracy according to operational total-degree reconstruction. Throughout the paper, ``accuracy'' means how well the degrees of banks, rather than the individual dyads, are replicated, in line with established empirical evidence identifying node degrees as a crucial input for the successful inference of higher-order network properties. Fifth, it reports supplementary diagnostics describing how much of the network is observed, how accurately hidden ties and aggregate connectivity are reconstructed, and how well dyads and bank degrees are ranked. It also checks temporal stability in a rolling lagged-fitness design where rankings are computed from historical aggregate activity rather than same-year information.
The baseline empirical application uses the 1999 e-MID interbank market, with $N=215$ banks and $12{,}514$ directed binary links. The results show that observation design matters substantially. Stripe reporting with total Fisher-information ranking reaches 80\% operational degree accuracy with $K=10$ reporting banks and 90\% accuracy with $K=54$ banks. In-block reporting requires $K=61$ and $K=143$ for the same targets. At the 90\% target, however, the two protocols use essentially the same amount of dyadic evidence: $20{,}250$ observed dyads under stripe and $20{,}306$ under in-block. The difference is that stripe places this evidence on complete incident rows and columns, which directly anchors the degree contributions of the selected banks and their counterparties. We then repeat the design over all adjacent yearly windows available in the data, using year-$t-1$ activity to rank banks for target year $t$. In the carry-forward check, a stripe policy calibrated to a 90\% target in one year delivers 90.71\% next-year accuracy on average. The core message is therefore operational and robust: for comparable dyadic evidence, observing complete incident rows and columns of a small set of information-rich banks is much more effective than observing only the internal block of a much larger reporting set.
The rest of the paper is organized as follows. Section~\ref{sec:related_literature} reviews the literature. Section~\ref{sec:model_design} presents the model, reporting protocols, calibration, selection policies, and metrics. Section~\ref{sec:data_preprocessing} describes the data. Section~\ref{sec:results} reports the empirical results. Section~\ref{sec:discussion_conclusion} discusses policy implications, limitations, and conclusions.

\section{Related literature}
\label{sec:related_literature}
This paper connects five literatures: supervisory data gaps and interbank-network reconstruction, fitness and maximum-entropy network ensembles, partial network observation, information-based measurement design, and directed financial-network structure. The common point is that incomplete bilateral data are not only a statistical limitation. They also reflect institutional choices about who reports, what is reported, and which part of the adjacency matrix becomes observable.

\subsection{Financial-network reconstruction and supervisory data gaps}
\label{subsec:lit_financial_reconstruction}

A central problem in empirical financial-network analysis is that policy makers often observe aggregate positions more easily than complete bilateral exposures. The policy relevance of this data gap became especially clear after the global financial crisis, when official and academic work emphasized the need to measure interconnectedness and bilateral exposures more directly \citep{Haldane2009,FSBIMF2009,Duffie2011}. Empirical studies of interbank markets show why this matters: interbank networks are sparse, heterogeneous, and often organized around core--periphery or tiered structures rather than dense random mixing \citep{Boss2004,BechAtalay2010,IntVeldVanLelyveld2014,HaldaneMay2011}.
Early reconstruction methods therefore relied heavily on maximum-entropy allocation, which is attractive because it allocates exposures in the least-informative way subject to known balance-sheet constraints. However, such methods usually produce dense networks, whereas observed interbank networks are sparse and relationship-based. This mismatch matters for systemic-risk analysis because dense reconstructions can smooth exposures across counterparties and understate concentration channels through which contagion may propagate \citep{Mistrulli2011,Upper2011,HalajKok2013}. This limitation motivated probabilistic and sparse reconstruction methods. Fitness-based approaches use node-level information to generate heterogeneous link probabilities, preserving sparsity and counterparty concentration more effectively than dense entropy allocations. In this literature, the fitness variable is not required to be a bilateral transaction strength: it is a node-level size, balance-sheet, or activity proxy that is available outside the missing bilateral matrix. Applications to economic and financial networks have shown that such exogenous node-level covariates, including balance-sheet and size-related information when available, can recover relevant topological and systemic-risk features under limited bilateral information \citep{Musmeci2013,Cimini2015,Squartini2018,Cimini2021,MarziSquartini2026}. Comparative studies further show that reconstruction quality depends on the target and on the information set: a method can match aggregate density while performing poorly for degree heterogeneity, weighted exposure allocation, or contagion outcomes, and no reconstruction method is uniformly best across all objectives and data environments \citep{Mastrandrea2014,Parisi2020,Anand2018}. Within this qualified comparison, maximum-entropy fitness-based methods have repeatedly performed well in settings where only limited information and node-level covariates are available, including interbank, financial, and other economic networks \citep{Mazzarisi2017,Anand2018,Lebacher2019,Ramadiah2020network,Xu2023}. We therefore use the directed fitness architecture as a parsimonious probabilistic backbone, while shifting the substantive question from method selection to reporting-policy design and operational node-level accuracy.

\subsection{Fitness models, maximum-entropy ensembles, and directed heterogeneity}
\label{subsec:lit_fitness_directed}

Fitness and hidden-variable models assign intrinsic node-level attributes to vertices and use these attributes to shape connection probabilities \citep{Caldarelli2002}.
They have been empirically validated in economic networks, most notably the world trade web \citep{GarlaschelliLoffredo2004,GarlaschelliLoffredo2008,FagioloSquartiniGarlaschelli2013, Duong2026} and financial networks \citep{Squartini2018,Squartini2017,Cimini2021,Bardoscia2021}. In interbank networks this is natural: banks differ in size, liquidity demand, market access, and trading intensity. A bank with high outgoing activity is more likely to lend to many counterparties; a bank with high incoming activity is more likely to borrow from many counterparties. Fitness models therefore provide a parsimonious way to map observed or proxy bank-level variables into link probabilities.
Maximum-entropy and statistical-mechanics approaches provide the broader ensemble framework. Network ensembles can be defined by constraints on expected degrees, strengths, reciprocity, or other sufficient statistics \citep{Jaynes1982,ParkNewman2004,Bianconi2009,SquartiniGarlaschelli2011,Squartini2017,YanLengZhu2016,Bargigli2014,Mastrandrea2014,GarlaschelliLoffredo2004Reciprocity,cimini2019statistical}. Maximum-likelihood calibration of these null models provides a principled way to extract unbiased information from observed network constraints \citep{GarlaschelliLoffredo2008,SquartiniGarlaschelli2011,Squartini2017,Bardoscia2021}. Closely related expected-degree and directed configuration models provide alternative soft-constraint baselines for sparse directed networks \citep{ChungLu2002,ChenOlveraCravioto2013}. 
In the present paper, in line with state-of-the-art approaches to network reconstruction \citep{Cimini2015,Squartini2018,Cimini2021,Squartini2017,Bardoscia2021}, the out- and in-fitness variables are treated as exogenous covariates, and only one global density parameter is estimated. This is less constrained than a full directed configuration model and more stable under partial reporting, because the number of unknown parameters does not grow with the number of banks.
According to several independent studies \citep{Anand2018,Mazzarisi2017,Lebacher2019,Ramadiah2020network,Xu2023}, these fitness-based network  reconstruction methods have been systematically found to outperform alternative probabilistic  methods.
A key to their success is a reliable reconstruction of node degrees; combined with the maximum-entropy nature of their mathematical construction, this result indicates that a key target for network reconstruction methods is indeed a reliable imputation of node degrees and not necessarily of individual dyads (which are actually maximally random in these models).
Directionality is essential in interbank markets. A directed edge from bank $i$ to bank $j$ represents lending by $i$ to $j$, so sender and receiver sides have different economic meanings.  Reciprocity and higher-order directed structure are also important in economic networks \citep{GarlaschelliLoffredo2004Reciprocity,FagioloSquartiniGarlaschelli2013}; in this paper they are treated as supplementary diagnostics and limitations rather than as imposed constraints.

\subsection{Partial observation, sampling mechanisms, and reporting protocols}
\label{subsec:lit_partial_observation}

Network sampling studies show that sample size alone does not determine information content. Different sampling mechanisms preserve different properties of the original network \citep{Kolaczyk2009,LeskovecFaloutsos2006,HandcockGile2010}. This point is important for network-model inference because parameters estimated from sampled subnetworks need not be consistent for the corresponding whole-network model unless the model family is compatible with the sampling operation \citep{ShaliziRinaldo2013}. The present paper does not assume such automatic consistency. Instead, it treats the sampling mechanism itself as a reporting design and evaluates the resulting operational reconstruction against a fully observed benchmark.
Induced-subgraph sampling observes ties among sampled nodes but ignores ties between sampled and unsampled nodes. Row--column or incident-dyad sampling instead observes ties incident to sampled nodes and gives direct information about sampled nodes' neighborhoods. This distinction maps directly into the two supervisory reporting protocols considered here. In-block reporting is analogous to induced-subgraph observation: if $K$ banks report, only dyads among those banks are revealed. Stripe reporting is closer to row--column observation: if a bank reports its counterparties, the policy maker observes the corresponding row and column. The two protocols may involve the same number of reporting institutions, but they reveal different parts of the matrix and induce different likelihoods for the density parameter. The reporting protocol is therefore a substantive design choice, not a technical detail.
The distinction is also economically meaningful. Under in-block reporting, interactions between reporters and non-reporters remain hidden, even though these cross-block relationships may be central for market connectivity. Under stripe reporting, each selected bank becomes an informational anchor: all of its lending and borrowing relationships are known exactly, and uncertainty is pushed into the residual network among non-reporters.

\subsection{Information-based design and directional reporting priorities}
\label{subsec:lit_information_design}

The fourth strand is experimental design. Fisher information is a standard local measure of how strongly observations identify an unknown parameter and is widely used to compare data-collection schemes \citep{ChalonerVerdinelli1995,RyanDrovandiMcGreePettitt2016}. Network tomography provides a close measurement-design analogue: Fisher-information criteria have been used to allocate probes or measurements across a network under information constraints \citep{He2015}. Here the unknown parameter is the scalar density parameter $g$, and each observed dyad contributes a dyad-level Fisher-information term. A reporting bank can therefore be ranked by the information contained in the dyads that its report would reveal.
Because the network is directed, information can be decomposed by market side. Outgoing information captures dyads in which the selected bank acts as lender; incoming information captures dyads in which it acts as borrower; total information combines the two. This decomposition corresponds to distinct supervisory questions. A policy maker focused on lending exposures may prefer outgoing information, while one focused on funding dependence may prefer incoming information. When both sides matter, total Fisher information provides a balanced criterion. The contribution is theoretical as well as empirical: the most informative bank is not necessarily the largest bank, but the bank whose incident dyads make the directed-fitness likelihood most sensitive to $g$.

\subsection{Directed interbank structure and positioning of this paper}
\label{subsec:lit_positioning}

The literature on empirical financial networks reinforces the need for a directed treatment. Interbank and payment networks are heterogeneous and relevant for systemic-risk propagation \citep{Soramaki2007,Iori2008,Bardoscia2021,Ramadiah2020network,Macchiati2022liquidity}. Studies of the e-MID network of interbank lending among Italian financial institutions show that network structure depends on aggregation horizons \citep{FingerFrickeLux2013}, and out-of-sample reconstruction work has used year-to-year e-MID snapshots to carry network information forward over time \citep{MarziSquartini2026}. Fitness-based descriptions have previously been used for the Italian interbank market \citep{DeMasiIoriCaldarelli2006,Cimini2015,Parisi2020}. Moreover, lending and borrowing roles need not coincide. Separate lending and borrowing coreness improves the description of e-MID and reveals substantial asymmetry between the two sides of the market \citep{FrickeLux2015}; related evidence documents core--periphery structure and market changes \citep{Kojaku2018Structural}. A rule based only on undirected centrality or total activity can therefore obscure directional information that is relevant for reconstruction.
Relative to this literature, the paper formulates reporting as a design problem for directed network reconstruction. The policy maker chooses a reporting set, the protocol determines the observed dyads, the directed fitness model imputes the hidden region, and the resulting operational network is evaluated against the full benchmark. This framing allows comparison through absolute operational accuracy thresholds, separates in-block and stripe observation, and interprets Fisher-information rankings in lender-side and borrower-side terms.
\section{Model and reporting design}
\label{sec:model_design}
\subsection{Directed fitness model}
\label{subsec:fitness_model}
Let $A\in\{0,1\}^{N\times N}$ denote the benchmark directed adjacency matrix. For $i\neq j$, $a_{ij}=1$ means that bank $i$ lends to bank $j$ at least once during the aggregation window, and $L^\star=\sum_{i\neq j}a_{ij}$ denotes the observed number of directed links. Each bank has an out-fitness $x_i$ and an in-fitness $y_i$. Conditional on the global density parameter $g>0$, the edge probability and its fitted value at reporting budget $K$ are
\[
p_{ij}(g)=\frac{g x_i y_j}{1+g x_i y_j},\qquad
\widehat p^{(K)}_{ij}=\frac{\widehat g_K x_i y_j}{1+\widehat g_K x_i y_j},\qquad i\neq j,
\]
where $\widehat g_K$ is estimated from the dyads observed under the reporting protocol. 
The model builds on the standard maximum-entropy fitness-based approach~\citep{Cimini2015,Cimini2021,Squartini2018} in terms of the definition of $p_{ij}(g)$, but implements it in a modified reporting setting. A number $K<N$ of reporting institutions disclose their individual connections either to the full set of the other $N-1$ institutions, under stripe reporting, or only to the subset of the other $K-1$ reporting institutions, under in-block reporting. The parameter $\widehat g_K$ is therefore estimated from a protocol-specific observed region rather than from the full matrix.
The model is deliberately simple: node heterogeneity is encoded in fixed directed fitness variables, while only one scalar density parameter is learned from partial reports. This makes the calibration stable when only a small fraction of dyads is observed and keeps the reporting-design problem focused on where the most useful dyadic evidence is located.
\subsection{Reporting protocols and observed dyads}
\label{subsec:reporting_protocols}
For a reporting budget $K$, a policy selects a reporting set $S_K\subseteq\{1,\ldots,N\}$ with $|S_K|=K$. The reporting protocol maps this set into an observed dyad set $\mathcal O_K$ and a hidden dyad set $\mathcal H_K$. We compare two protocols,
\[
\begin{aligned}
\mathcal O_K^{\mathrm{in\text{-}block}}
  &=\{(i,j):i,j\in S_K,\ i\neq j\},\\
\mathcal O_K^{\mathrm{stripe}}
  &=\{(i,j):i\in S_K\ \text{or}\ j\in S_K,\ i\neq j\}.
\end{aligned}
\]
with hidden region $\mathcal H_K=\{(i,j):i\neq j,\ (i,j)\notin\mathcal O_K\}$.
In-block reporting observes only the subnetwork among reporting banks. Stripe reporting observes complete rows and columns for reporting banks. Therefore the two protocols reveal very different information at the same $K$. The number of dyads entering the likelihood is
\[
\begin{aligned}
|\mathcal O_K^{\mathrm{in\text{-}block}}|&=K(K-1),\\
|\mathcal O_K^{\mathrm{stripe}}|
  &=N(N-1)-(N-K)(N-K-1)\\
  &=K(2N-K-1).
\end{aligned}
\]
These counts exclude self-loops. They will be useful below because the empirical results show that stripe reporting can require far fewer reporting institutions even when the total number of observed dyads is comparable.
\begin{figure}[t]
\centering
\resizebox{0.95\columnwidth}{!}{%
\begin{tikzpicture}
  \begin{scope}
    \draw[thick] (0,0) rectangle (6,6);
    \fill[black!50] (0,4.2) rectangle (1.8,6);
    \fill[pattern=north west lines, pattern color=black] (0,4.2) rectangle (6,6);
    \fill[pattern=north west lines, pattern color=black] (0,0) rectangle (1.8,6);
    \draw (0,4.2) -- (6,4.2);
    \draw (1.8,0) -- (1.8,6);
    \coordinate (m) at (6,3);
  \end{scope}
  \node[anchor=west] at ([xshift=1.5cm]m) {
    \begin{tabular}{@{}l@{}}
      \begin{tikzpicture}[baseline=0.5ex]
        \fill[black!50] (0,0) rectangle (0.4,0.4);
        \draw (0,0) rectangle (0.4,0.4);
      \end{tikzpicture}
      \quad in-block region $\mathcal O_K^{\mathrm{in\text{-}block}}$ \\[1.0em]
      \begin{tikzpicture}[baseline=0.5ex]
        \draw[pattern=north west lines, pattern color=black] (0,0) rectangle (0.4,0.4);
      \end{tikzpicture}
      \quad stripe region $\mathcal O_K^{\mathrm{stripe}}$ \\[1.0em]
      \begin{tikzpicture}[baseline=0.5ex]
        \fill[white] (0,0) rectangle (0.4,0.4);
        \draw (0,0) rectangle (0.4,0.4);
      \end{tikzpicture}
      \quad hidden region
    \end{tabular}
  };
\end{tikzpicture}%
}
\caption{Observation regions under partial reporting. The in-block protocol observes only the internal block among reporting banks. The stripe protocol observes all dyads incident to reporting banks.}
\label{fig:inblock-vs-stripe}
\end{figure}
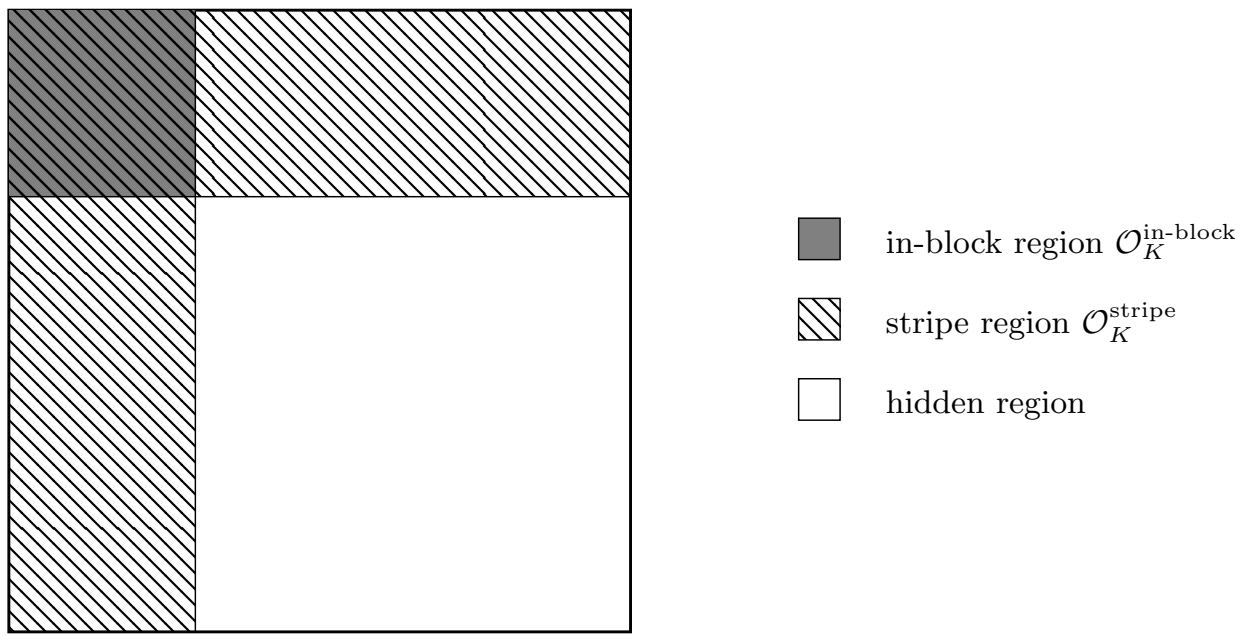

\subsection{Likelihood, Fisher information, and Jeffreys-prior calibration}
\label{subsec:likelihood_map}
Let $D_K^{\mathrm{obs}}=\{a_{ij}:(i,j)\in\mathcal O_K\}$ denote the reported dyads. Under conditional dyadic independence, the observed-data log-likelihood is
\[
\begin{aligned}
\ell_K(g)=\sum_{(i,j)\in\mathcal O_K}\Bigl[&a_{ij}\log p_{ij}(g)\\
&+\bigl(1-a_{ij}\bigr)\log\bigl(1-p_{ij}(g)\bigr)\Bigr].
\end{aligned}
\]
For a Bernoulli dyad with probability $p_{ij}(g)$, the Fisher-information contribution is
\[
\mathcal I_{ij}(g)=\frac{\bigl(\partial_g p_{ij}(g)\bigr)^2}{p_{ij}(g)(1-p_{ij}(g))}.
\]
Substituting the directed fitness probability gives
\[
\partial_g p_{ij}(g)=\frac{x_i y_j}{(1+g x_i y_j)^2},
\qquad
\mathcal I_{ij}(g)=\frac{x_i y_j}{g(1+g x_i y_j)^2}.
\]
The partial Fisher information under budget $K$ is therefore
\[
I_K(g)=\sum_{(i,j)\in\mathcal O_K}\frac{x_i y_j}{g(1+g x_i y_j)^2}.
\]
Fisher information is used for both inference and design. For inference, it is the local expected curvature of the likelihood and measures how sharply the observed dyads identify the scalar density parameter $g$. When $K$ is small, the likelihood can be weak or boundary-prone; observing dyads with larger Fisher contributions makes the calibration less fragile. 
By design, the dyad-level expression above is additive. This makes it possible to aggregate information over all dyads incident to a bank and to obtain a transparent node-level reporting score. The score does not ask whether a realized edge is present; it asks whether observing the dyads associated with a bank would be statistically informative about the global density of the directed fitness ensemble.
The estimation of $g$ is performed with a budget-dependent Jeffreys prior \citep{Jeffreys1946,BergerBernardoSun2009} and log-posterior
\[
\begin{aligned}
\pi_J(g\mid K)&\propto\sqrt{I_K(g)},\\
\log p(g\mid D_K^{\mathrm{obs}})
  &=\ell_K(g)+\frac12\log I_K(g)+C,
\end{aligned}
\]
where $C$ is independent of $g$. We report the maximum-likelihood estimate (MLE) and the maximum-a-posteriori estimate (MAP):
\[
\begin{aligned}
g_{\mathrm{MLE},K}&=\arg\max_{g>0}\ell_K(g),\\
g_{\mathrm{MAP},K}&=\arg\max_{g>0}
\left[\ell_K(g)+\frac12\log I_K(g)\right].
\end{aligned}
\]
The operational estimate used for reconstruction is $g_{\mathrm{MAP},K}$ because it is more stable when the observed network is sparse; henceforth, $\widehat g_K\equiv g_{\mathrm{MAP},K}$. The Jeffreys term regularizes weak small-$K$ likelihoods. For larger $K$, the likelihood accumulates over many observed dyads and dominates the logarithmic Jeffreys correction, so MAP and MLE become practically indistinguishable. The full-network MLE is used only as a calibration check because it exactly matches the expected and observed number of links in the one-parameter fitness model.
\subsection{Reporting policies}
\label{subsec:reporting-policies}
We compare activity-based and information-based node rankings. Activity-based policies select the top-$K$ banks by directed fitness:
\begin{itemize}[leftmargin=1.2cm,nosep]
    \item Total fitness ranking: rank banks by $x_i+y_i$;
    \item Outgoing fitness ranking: rank banks by $x_i$;
    \item Incoming fitness ranking: rank banks by $y_i$.
\end{itemize}
Information-based policies use dyad-level Fisher information at a reference density value $g_{\mathrm{ref}}$. In the 1999 benchmark, $g_{\mathrm{ref}}$ is the full-network MAP calibration $g_{\mathrm{MAP},\mathrm{full}}$, so the benchmark should be interpreted as an empirical reference design. In the rolling ex-ante experiment introduced below, $g_{\mathrm{ref}}$ is instead estimated from the previous year's network and is therefore available before the target-year reporting requirement is imposed. Define
\[
I_i^{\mathrm{out}}(g)=\sum_{j\neq i}\mathcal I_{ij}(g),\qquad I_i^{\mathrm{in}}(g)=\sum_{j\neq i}\mathcal I_{ji}(g),
\]
and
\[
I_i^{\mathrm{total}}(g)=I_i^{\mathrm{out}}(g)+I_i^{\mathrm{in}}(g).
\]
The information policies are fixed node-level rankings:
\begin{itemize}[leftmargin=1.2cm,nosep]
    \item Total Fisher-information ranking: rank banks by $I_i^{\mathrm{total}}(g_{\mathrm{ref}})$;
    \item Outgoing Fisher-information ranking: rank banks by $I_i^{\mathrm{out}}(g_{\mathrm{ref}})$;
    \item Incoming Fisher-information ranking: rank banks by $I_i^{\mathrm{in}}(g_{\mathrm{ref}})$.
\end{itemize}
These policies are not greedy set-level marginal-information designs. They simply select the top-$K$ banks according to a precomputed node score.

\subsection{Lagged-fitness reporting design}
\label{subsec:lagged_fitness_design}
The baseline 1999 experiment uses contemporaneous transaction weights to construct a benchmark fitness ranking. To test whether the same reporting logic can be implemented with ex-ante information, we also define a rolling lagged-fitness design. Let $A^{(t)}$ denote the binary target network in year $t$ and let $V_t$ be the active target-year bank set. For each target year $t$, the reporting policy is chosen before observing the full target-year adjacency matrix. The only node-level information used for ranking is aggregate directed activity from the previous year.
Let $w_{ij,\tau}$ denote the transaction weight from bank $i$ to bank $j$ at time $\tau$. For each bank $i\in V_t$, previous-year outgoing and incoming activity are computed as
\[
s_{i,t-1}^{\mathrm{out}}=\sum_{\tau\in t-1}\sum_j w_{ij,\tau},\qquad
s_{i,t-1}^{\mathrm{in}}=\sum_{\tau\in t-1}\sum_j w_{ji,\tau},
\]
with normalization $\bar s_{t-1}=W_{t-1}/N_{t-1}$, where $W_{t-1}$ is total transaction weight and $N_{t-1}$ is the number of active banks in the previous year. The lagged fitness covariates used to rank target-year banks are
\[
\begin{aligned}
x_i^{(t-1)}&=\max\left\{\frac{s_{i,t-1}^{\mathrm{out}}}{\bar s_{t-1}},\varepsilon\right\},\\
y_i^{(t-1)}&=\max\left\{\frac{s_{i,t-1}^{\mathrm{in}}}{\bar s_{t-1}},\varepsilon\right\}.
\end{aligned}
\]
where a small $\varepsilon>0$ is assigned to banks that are active in year $t$ but absent on one side of the market in year $t-1$. This convention makes the out-of-sample exercise conservative because newly active or re-entering banks cannot be ranked highly unless they had previous aggregate activity.
The rolling design is recomputed separately for every adjacent train--target pair. First, the previous-year activity vector defines the fitness rankings and the Fisher-information rankings for year $t$. The Fisher scores use the same lagged covariates and a previous-year reference calibration $g_{\mathrm{ref}}^{(t-1)}$, so the ranking step does not use the target-year binary matrix. Second, for each reporting budget $K$ and protocol, the top-$K$ banks according to that year-specific ranking define $S_{K,t}$. Third, after the reporting set is fixed, the target-year reporting protocol reveals the corresponding observed region $\mathcal O_{K,t}$ of $A^{(t)}$, and the target-year density parameter $\widehat g_{K,t}$ is estimated from those observed dyads only. Fourth, the operational matrix for year $t$ keeps the reported dyads exact and imputes the hidden dyads with the fitted probabilities. Therefore the target-year links enter calibration and evaluation only through the dyads that would be reported under the policy; they do not enter the ex-ante construction of the ranking.
This design separates three objects that are identical in the contemporaneous benchmark but distinct in a deployable policy: the historical information used to rank banks, the target-year reports used to calibrate $\widehat g_{K,t}$, and the full target-year network used only for evaluation. The rolling experiment is therefore a robustness check for replacing contemporaneous transaction strengths by historical aggregate activity.
Because $N_t$ changes over time, the rolling results report both the number of reporting banks and the normalized reporting burden
\[
f^{\mathrm{bank}}_{K,t}=\frac{K}{N_t},\qquad
f^{\mathrm{dyad}}_{K,t}=\frac{|\mathcal O_{K,t}|}{N_t(N_t-1)}.
\]
We also compute a carry-forward diagnostic, defined after introducing the operational degree-error measure in Section~\ref{subsec:operational_accuracy_metrics}. It asks whether a reporting budget calibrated in one year remains approximately valid out of sample in the next year.
\subsection{Operational reconstruction}
\label{subsec:operational_reconstruction}
The object relevant to a policy maker is not a fully predicted binary matrix. Reported dyads are observed exactly, and only hidden dyads are imputed. The operational probability matrix is therefore
\[
\widetilde p^{(K)}_{ij}=\begin{cases}
a_{ij}, & (i,j)\in\mathcal O_K,\\[-0.1em]
\widehat p^{(K)}_{ij}, & (i,j)\in\mathcal H_K.
\end{cases}
\]
The matrix $\widetilde P^{(K)}$ with entries $\{\widetilde p^{(K)}_{ij}\}_{ij}$ is an expected operational network, not a sampled binary realization. It is the network available after the reporting requirement is imposed: exact $0/1$ observations on reported dyads plus model-imputed probabilities for unreported dyads. This definition avoids artificial Monte Carlo noise and directly measures the value of a reporting policy.
\subsection{Operational accuracy and supplementary diagnostics}
\label{subsec:operational_accuracy_metrics}
Table~\ref{tab:metric_roles} provides a roadmap of the metrics used in the analysis. It identifies the sole threshold metric and distinguishes the supplementary and rolling diagnostics; their formal definitions are given in the following subsections.
\begin{table*}[t]
\centering
\scriptsize
\setlength{\tabcolsep}{3pt}
\renewcommand{\arraystretch}{1.12}
\begin{tabular}{p{0.16\textwidth}p{0.23\textwidth}p{0.33\textwidth}p{0.18\textwidth}}
\toprule
Short description & Metric & What it measures & Role \\
\midrule
Degree error & $\mathrm{DegMAE}_{\mathrm{op}}$ & Operational total-degree profile error & Main threshold metric \\
Observed dyads & $|\mathcal O_K|$ & Observed dyads entering the likelihood & Supplementary submetric \\
Observed fraction & $f^{\mathrm{dyad}}_K=|\mathcal O_K|/[N(N-1)]$ & Observed dyads as a share of possible directed dyads & Supplementary submetric \\
Brier improvement & $\mathrm{RBI}_{\mathrm{op}}$ & Relative Brier improvement over density-only null & Supplementary submetric \\
Hidden Brier improvement & $\mathrm{RBI}_{\mathcal H}$ & Relative Brier improvement on imputed hidden dyads only & Supplementary submetric \\
Link-count error & $\mathrm{RelErr}_{L,\mathrm{op}}$ & Relative error in expected total link count & Supplementary submetric \\
Ranking diagnostics & AUC, AP, degree Spearman $\rho_k$ & Dyad ranking and degree-profile alignment & Supplementary submetrics \\
Reporter fraction & $f^{\mathrm{bank}}_{K,t}=K/N_t$ & Reporting banks as a share of active target-year banks & Rolling burden diagnostic \\
Observed fraction, rolling & $f^{\mathrm{dyad}}_{K,t}=|\mathcal O_{K,t}|/[N_t(N_t-1)]$ & Observed dyads as a share of possible target-year dyads & Rolling evidence diagnostic \\
Carry-forward accuracy & $\mathrm{Acc}^{\mathrm{cf}}_{q,t+1}$ & Next-year accuracy after calibrating a policy to target $q$ in year $t$ & Carry-forward stability diagnostic \\
\bottomrule
\end{tabular}
\caption{Metric roles. Only operational total-degree error defines reporting thresholds. The remaining quantities are reported as supplementary diagnostics at the four degree-selected budgets.}
\label{tab:metric_roles}
\end{table*}

\subsubsection{Absolute operational accuracy thresholds}
The main policy question is absolute: what is the minimum number of reporting banks needed for the operational network to reach $80\%$ or $90\%$ of the true network according to a structural metric? In this paper the threshold analysis is based only on operational total-degree reconstruction. For any lower-is-better operational error $M(K)$, define
\[
\begin{aligned}
\mathrm{Acc}_M(K)&=1-M(K),\\
K_q^{\mathrm{abs}}
  &=\min\{K:\mathrm{Acc}_M(K)\ge q\}\\
  &=\min\{K:M(K)\le 1-q\},
\end{aligned}
\]
for target $q\in\{0.80,0.90\}$.
We report first-hit and stable thresholds. The first-hit threshold is the first $K$ satisfying the target. The stable threshold is the first $K$ such that the target remains satisfied for all larger budgets. In the empirical results the first-hit and stable degree thresholds coincide, so the threshold values have a clean policy interpretation.

\subsubsection{Degree-profile accuracy}
In order to define a reconstruction accuracy score, we identify the quality of reconstruction of the node degrees. This is in line with the aforementioned empirical evidence \citep{Anand2018,Mazzarisi2017,Lebacher2019,Ramadiah2020network,Xu2023} documenting the success of fitness-based reconstruction methods \citep{Cimini2015,Squartini2018,Cimini2021,Squartini2017,Bardoscia2021} in replicating higher-order network properties once they reliably reconstruct node degrees, which are the defining ingredients of the maximum-entropy construction \citep{Squartini2017,cimini2019statistical} behind the methods themselves.
Indeed, the maximum-entropy nature of these methods implies that individual dyads are maximally random, under the constraint that each node degree fluctuates around a target value identified by the chosen empirical fitness variables.
Individual dyads are therefore not an informative reconstruction target for these methods.

Our main structural metric is the operational total-degree mean absolute error (MAE), normalized by the mean true total degree and denoted $\mathrm{DegMAE}_{\mathrm{op}}$. True and operational degrees are
\[
\begin{aligned}
k_i^{\mathrm{out}}&=\sum_{j\neq i}a_{ij},\qquad
k_i^{\mathrm{in}}=\sum_{j\neq i}a_{ji},\\
k_i&=k_i^{\mathrm{out}}+k_i^{\mathrm{in}},\\
\widetilde k_i(K)&=\sum_{j\neq i}\widetilde p^{(K)}_{ij}
+\sum_{j\neq i}\widetilde p^{(K)}_{ji}.
\end{aligned}
\]
The main error is
\[
\mathrm{DegMAE}_{\mathrm{op}}(K)=\frac{N^{-1}\sum_{i=1}^N|\widetilde k_i(K)-k_i|}{N^{-1}\sum_{i=1}^Nk_i}.
\]
Thus $80\%$ operational degree-profile accuracy means $\mathrm{DegMAE}_{\mathrm{op}}(K)\le0.20$, and $90\%$ accuracy means $\mathrm{DegMAE}_{\mathrm{op}}(K)\le0.10$. This is the main policy metric because it is node-level: it is less strict than recovering every dyad, but more informative than matching only the total number of links.
For the rolling experiment, let $\mathrm{DegMAE}^{(t+1)}_{\mathrm{op}}(K)$ denote the same normalized degree error evaluated on the target network in year $t+1$. If $K_{q,t}$ is the stable reporting size that reaches target $q$ in year $t$, the carry-forward accuracy is
\[
\mathrm{Acc}^{\mathrm{cf}}_{q,t+1}=1-\mathrm{DegMAE}^{(t+1)}_{\mathrm{op}}(K_{q,t}).
\]
\subsubsection{Supplementary dyad- and aggregate-level diagnostics}
The degree profile is the only threshold criterion. We nevertheless report a set of submetrics at the selected budgets to describe how the operational reconstruction behaves beyond the main error. The observed-dyad count is $|\mathcal O_K|$, and the observed-dyad fraction is
\[
f^{\mathrm{dyad}}_K=\frac{|\mathcal O_K|}{N(N-1)}.
\]
These quantities measure how much dyadic evidence enters the likelihood. The operational Brier score \citep{Brier1950,GneitingRaftery2007} is
\[
\mathrm{Brier}_{\mathrm{op}}(K)=\frac{1}{N(N-1)}\sum_{i\ne j}
\left(\widetilde p^{(K)}_{ij}-a_{ij}\right)^2.
\]
For the 1999 e-MID network, whose density is $d=L^\star/[N(N-1)]=0.2720$, a density-only Bernoulli baseline already has Brier error close to $d(1-d)\simeq0.198$. Therefore we report the relative Brier improvement (RBI) over this null model,
\[
\mathrm{RBI}_{\mathrm{op}}(K)=1-\frac{\mathrm{Brier}_{\mathrm{op}}(K)}{d(1-d)}.
\]
We also compute a hidden-region version,
\[
\begin{aligned}
\mathrm{Brier}_{\mathcal H}(K)
  &=\frac{1}{|\mathcal H_K|}\sum_{(i,j)\in\mathcal H_K}
    \left(\widehat p^{(K)}_{ij}-a_{ij}\right)^2,\\
\mathrm{RBI}_{\mathcal H}(K)
  &=1-\frac{\mathrm{Brier}_{\mathcal H}(K)}{d(1-d)}.
\end{aligned}
\]
which isolates the dyads that are actually imputed rather than observed. Finally, aggregate link-count calibration is summarized by
\[
\mathrm{RelErr}_{L,\mathrm{op}}(K)=\frac{|\sum_{i\ne j}\widetilde p^{(K)}_{ij}-L^\star|}{L^\star}.
\]
The empirical tables also report the area under the receiver operating characteristic curve (AUC), average precision (AP), and the Spearman correlation $\rho_k$ between true and operational total degrees. These diagnostics are useful for interpretation but are not structural accuracy targets. A small link-count error can occur even when expected links are assigned to the wrong banks, and low Brier thresholds can be too permissive relative to the density-only baseline. For this reason, the empirical analysis first identifies the four degree-accuracy budgets and then reports observed-dyad coverage, relative Brier improvement, hidden-region relative Brier improvement, link-count error, AUC, AP, and degree-rank correlation only at those selected budgets.
\subsubsection{Observed and hidden decompositions}
Observed- and hidden-region errors are retained only to locate where the operational error comes from at selected budgets. For a region $\mathcal R\in\{\mathcal O_K,\mathcal H_K\}$, define
\[
\begin{aligned}
\widehat k_{i,\mathcal R}^{\mathrm{out}}
  &=\sum_{j:(i,j)\in\mathcal R}\widehat p^{(K)}_{ij},&
\widehat k_{i,\mathcal R}^{\mathrm{in}}
  &=\sum_{j:(j,i)\in\mathcal R}\widehat p^{(K)}_{ji},\\
k_{i,\mathcal R}^{\mathrm{out}}
  &=\sum_{j:(i,j)\in\mathcal R}a_{ij},&
k_{i,\mathcal R}^{\mathrm{in}}
  &=\sum_{j:(j,i)\in\mathcal R}a_{ji}.
\end{aligned}
\]
The regional total-degree diagnostic is
\[
\mathrm{DegMAE}_{\mathcal R}(K)=\frac{\sum_i\left|\left(\widehat k_{i,\mathcal R}^{\mathrm{out}}+\widehat k_{i,\mathcal R}^{\mathrm{in}}\right)-\left(k_{i,\mathcal R}^{\mathrm{out}}+k_{i,\mathcal R}^{\mathrm{in}}\right)\right|}{\sum_i k_i}.
\]
The denominator is the full-network total degree, so observed and hidden diagnostics remain numerically stable even when the region is small. These decompositions should not be read as ordinary learning curves because $\mathcal O_K$ and $\mathcal H_K$ change with $K$. They are used only to interpret where degree-profile error remains at a selected reporting budget.

\section{Data and preprocessing}
\label{sec:data_preprocessing}
\subsection{The e-MID interbank data}
\label{subsec:emid_data}
The empirical analysis uses transaction-level data from the e-MID interbank market. e-MID was an electronic market for unsecured interbank deposits and has been widely used to study the topology and dynamics of interbank lending networks. The raw data contain the transaction date, the lending bank, the borrowing bank, and the transaction weight. The detailed baseline exercise focuses on calendar year 1999, the first year in the sample. After parsing the date column and retaining only 1999 transactions, the filtered sample contains $143{,}047$ transactions. For the rolling lagged-fitness robustness analysis, we use all adjacent yearly windows available in the data, from train--target pair 1999--2000 through 2011--2012. The target-year networks in this rolling exercise contain between 97 and 195 active banks, between 1,619 and 10,502 directed binary links, and densities between 0.1481 and 0.2776. The number of banks in the network varies from year to year and tends to decrease over time.
\subsection{Binary directed benchmark network}
\label{subsec:binary_benchmark}
From these transactions, we construct a binary directed network. A directed edge $i\to j$ is present if at least one transaction from bank $i$ to bank $j$ is observed during 1999:
\[
a_{ij}=\mathbf{1}\{\text{at least one transaction }i\to j\text{ occurs in 1999}\}.
\]
Multiple transactions between the same ordered pair are collapsed into one binary directed edge, and self-loops are excluded. The set of banks is the union of all institutions appearing either as lenders or as borrowers. This preprocessing yields a benchmark binary directed network with
\[
N=215,
\qquad
L^\star=12{,}514,
\qquad
\frac{L^\star}{N(N-1)}=0.2720.
\]
\subsection{Directed fitness covariates}
\label{subsec:fitness_covariates}
The fitness variables are computed from transaction weights. This means that the 1999 benchmark uses more node-level information than the binary adjacency matrix alone, and it should be read as an empirical benchmark for what a good directed activity proxy can deliver. This is a data limitation of the anonymized e-MID sample, not a conceptual requirement of the reporting design. In the fitness-model literature, node fitness is interpreted as an exogenous size, balance-sheet, activity, or attractiveness variable shaping link probabilities \citep{Caldarelli2002,GarlaschelliLoffredo2004,DeMasiIoriCaldarelli2006,Musmeci2013,Cimini2015,Squartini2018,Cimini2021}. In applications with identified institutions, the same role can be played by ex-ante observable balance-sheet variables such as total assets, aggregate borrowing or lending activity, or other size measures known to the regulator before bilateral reporting is imposed. Prior work in this maximum-entropy fitness family shows that such node-level proxies can be informative for reconstructing economic and financial networks when bilateral links are missing \citep{Musmeci2013,Cimini2015,Squartini2018,Cimini2021,MarziSquartini2026}. Because the e-MID data used here anonymize bank identities, we cannot merge the transaction records with external total-assets or balance-sheet data. Transaction weights therefore provide the only available directed activity proxy in the baseline exercise, while the rolling lagged-fitness experiment below tests the weaker and more deployable requirement that the ranking can be computed from historical aggregate activity rather than contemporaneous bilateral links.
Every transaction contributes once to total outgoing weight and once to total incoming weight, so aggregate outgoing and incoming weights are identical at the market level. At the bank level, however, the two quantities are different and measure directed activity on the lending and borrowing sides. For bank $i$, define
\[
\begin{aligned}
s_i^{\mathrm{out}}&=\sum_{\text{transactions }i\to j}w_{ij},\\
s_i^{\mathrm{in}}&=\sum_{\text{transactions }j\to i}w_{ji},\\
W&=\sum_i s_i^{\mathrm{out}}=\sum_i s_i^{\mathrm{in}}.
\end{aligned}
\]
Thus the two fitness variables use the same normalization denominator, the market-average transaction weight $\bar s=W/N$:
\[
x_i=\frac{s_i^{\mathrm{out}}}{\bar s},\qquad y_i=\frac{s_i^{\mathrm{in}}}{\bar s}.
\]
This common denominator makes the two normalized fitness scales directly comparable: differences between $x_i$ and $y_i$ come from the bank-level lending and borrowing numerators, not from different aggregate market totals. The maximum normalized out-fitness is approximately $9.21$, whereas the maximum normalized in-fitness is approximately $26.67$. The incoming side of the 1999 network is therefore more concentrated than the outgoing side, even though the aggregate incoming and outgoing transaction weights are identical. The binary adjacency matrix is the reconstruction target, while weighted strengths are used only to define fitness covariates. The theoretical requirement is not that the proxy be a transaction strength specifically, but that it provide a node-level fitness variable correlated with heterogeneous connection propensities. The rolling experiment implements this weaker interpretation by using previous-year aggregate transaction activity as the fitness proxy for the next-year target network. Across the 13 target years, between 16.5\% and 26.8\% of target-year banks have no lagged activity on at least one market side; these banks receive the small baseline fitness $\varepsilon$ in the rolling ranking.

\subsection{Descriptive network diagnostics}
\label{subsec:data_descriptives}
\begin{figure}[t]
\centering
\safeincludegraphics[width=0.95\columnwidth]{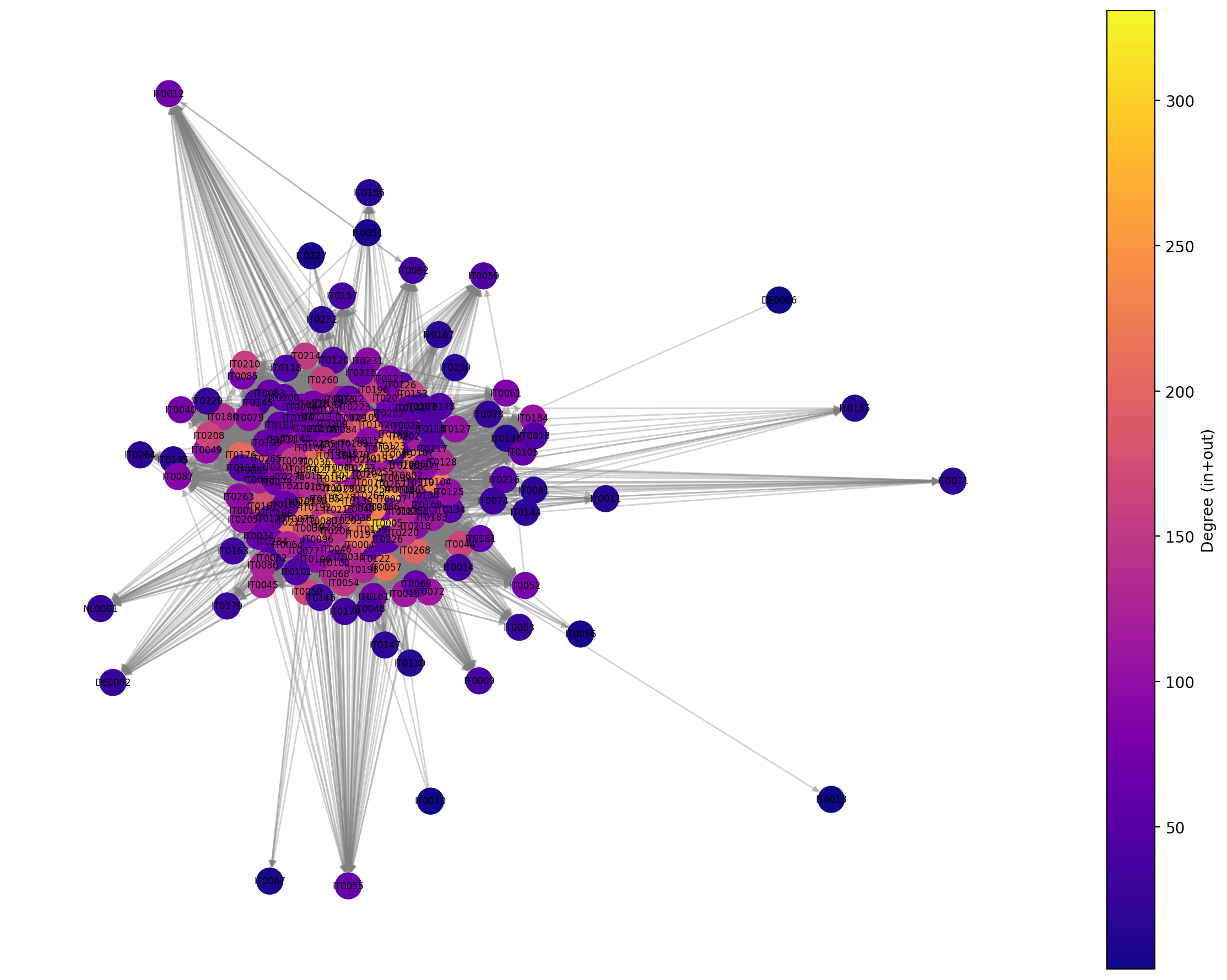}
\caption{Binary directed e-MID interbank network in 1999. Node color indicates total degree.}
\label{fig:network1999}
\end{figure}
Figure~\ref{fig:network1999} provides descriptive evidence on the topology that the reporting policy must recover. The network is not homogeneous: a dense central region coexists with a set of peripheral institutions connected by relatively few relationships. This visual structure is important for reconstruction because missing dyads involving core banks have a larger effect on degree profiles than missing dyads among low-activity peripheral banks. It also motivates selection rules that prioritize informationally central institutions rather than treating all banks as equally informative.
\begin{figure}[htbp]
\centering
\safeincludegraphics[width=\columnwidth]{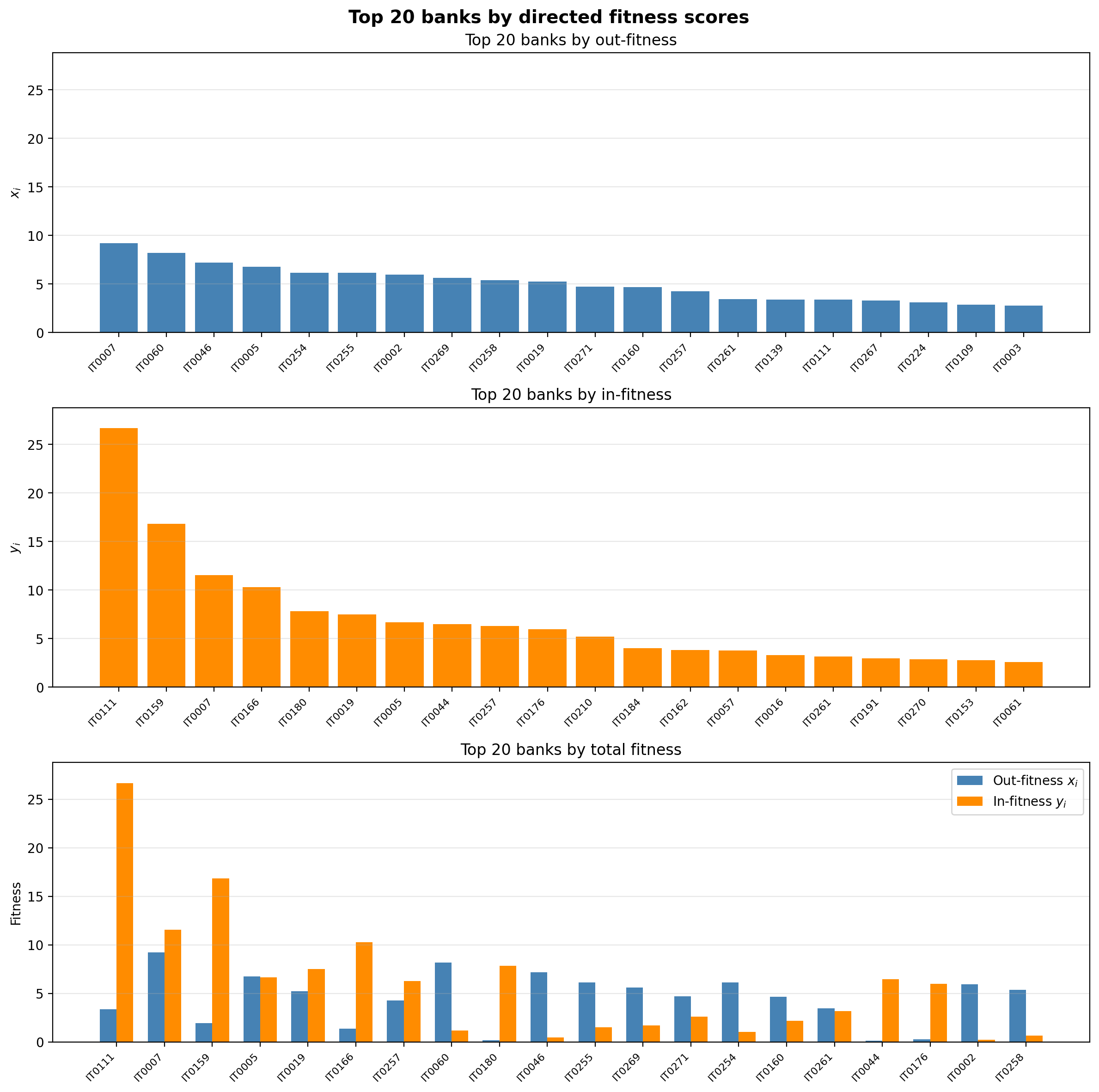}
\caption{Top 20 banks by directed fitness scores: out-fitness, in-fitness, and total fitness.}
\label{fig:fitness1999}
\end{figure}
Figure~\ref{fig:fitness1999} shows that the out- and in-fitness rankings select different institutions. The upper panel indicates a relatively gradual decline among the largest out-fitness banks, while the middle panel shows a much more concentrated borrower-side distribution. The bottom panel confirms that high total activity can come from either side of the market. This descriptive asymmetry justifies treating outgoing, incoming, and total reporting priorities separately in the empirical design.

\section{Empirical results}
\label{sec:results}
The empirical analysis uses absolute operational degree accuracy as the main policy criterion. The main question is: what is the minimum number of reporting banks required to reconstruct at least $80\%$ or $90\%$ of the true network according to the operational degree profile? Dyad-level calibration and aggregate link-count quantities are treated as supplementary submetrics. They are not used to determine reporting thresholds; instead, they are reported at the four budgets selected by the degree-accuracy criterion.
\subsection{Calibration and posterior concentration}
\label{subsec:posterior_calibration}
\begin{figure*}[t]
\centering
\safeincludegraphics[width=0.78\textwidth]{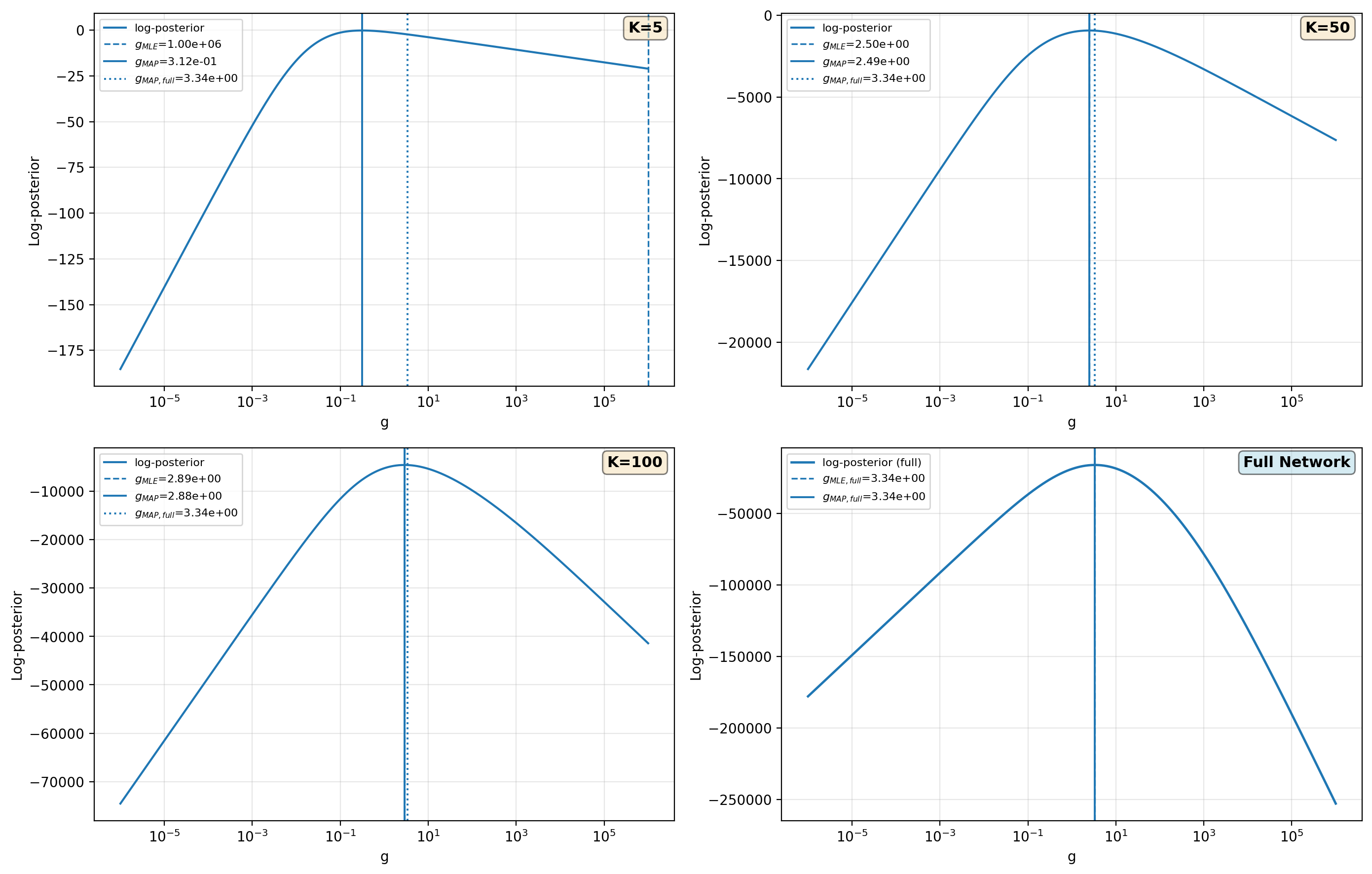}
\caption{Log-posterior diagnostics for in-block reporting under the total fitness ranking.}
\label{fig:posterior_inblock}
\end{figure*}

\begin{figure*}[t]
\centering
\safeincludegraphics[width=0.78\textwidth]{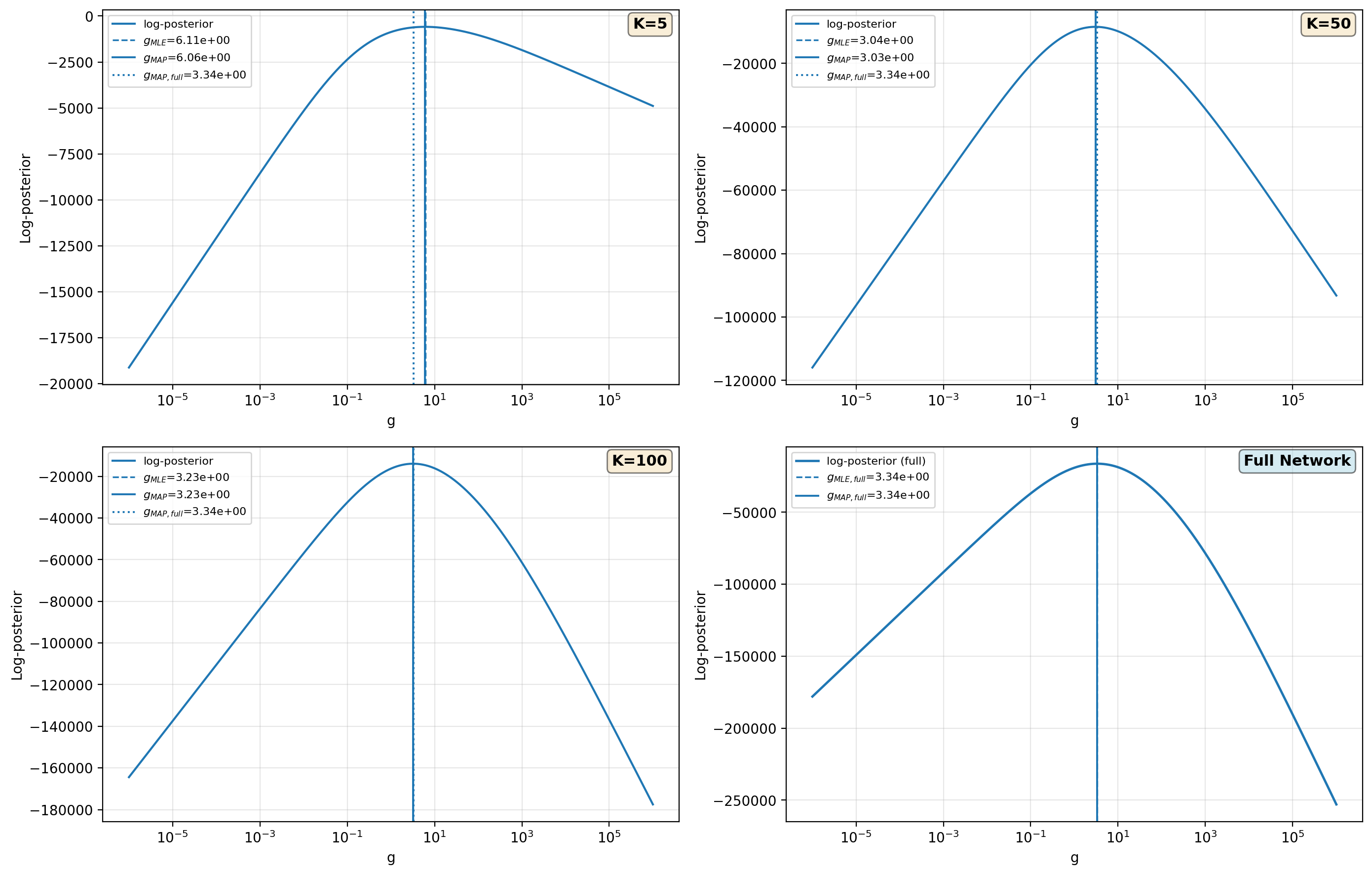}
\caption{Log-posterior diagnostics for stripe reporting under the total fitness ranking.}
\label{fig:posterior_stripe}
\end{figure*}

The full-network calibration is a useful sanity check. Let $L$ denote the model total link count. The continuous MLE gives $g_{\mathrm{MLE},\mathrm{full}}=3.344938$ and exactly matches the expected and observed number of links, $E[L\mid g_{\mathrm{MLE},\mathrm{full}}]=12514=L^\star$. The full-network MAP is $g_{\mathrm{MAP},\mathrm{full}}=3.344130$ and gives $E[L\mid g_{\mathrm{MAP},\mathrm{full}}]=12513.03$, a relative error below $10^{-4}$. Thus MAP and MLE are effectively identical when all dyads are available.
Figures~\ref{fig:posterior_inblock} and~\ref{fig:posterior_stripe} show why MAP remains useful under partial reporting. At small $K$, in-block reporting observes very few dyads and the likelihood can be weakly informative. The Jeffreys correction stabilizes the estimate. Stripe reporting concentrates faster because the same $K$ reveals complete rows and columns for selected banks. These figures justify using MAP for partial-reporting reconstruction and MLE only as a full-information calibration benchmark.
\subsection{Operational error curves}
\label{subsec:operational_curves}
\begin{figure*}[t]
\centering
\safeincludegraphics[width=0.82\textwidth]{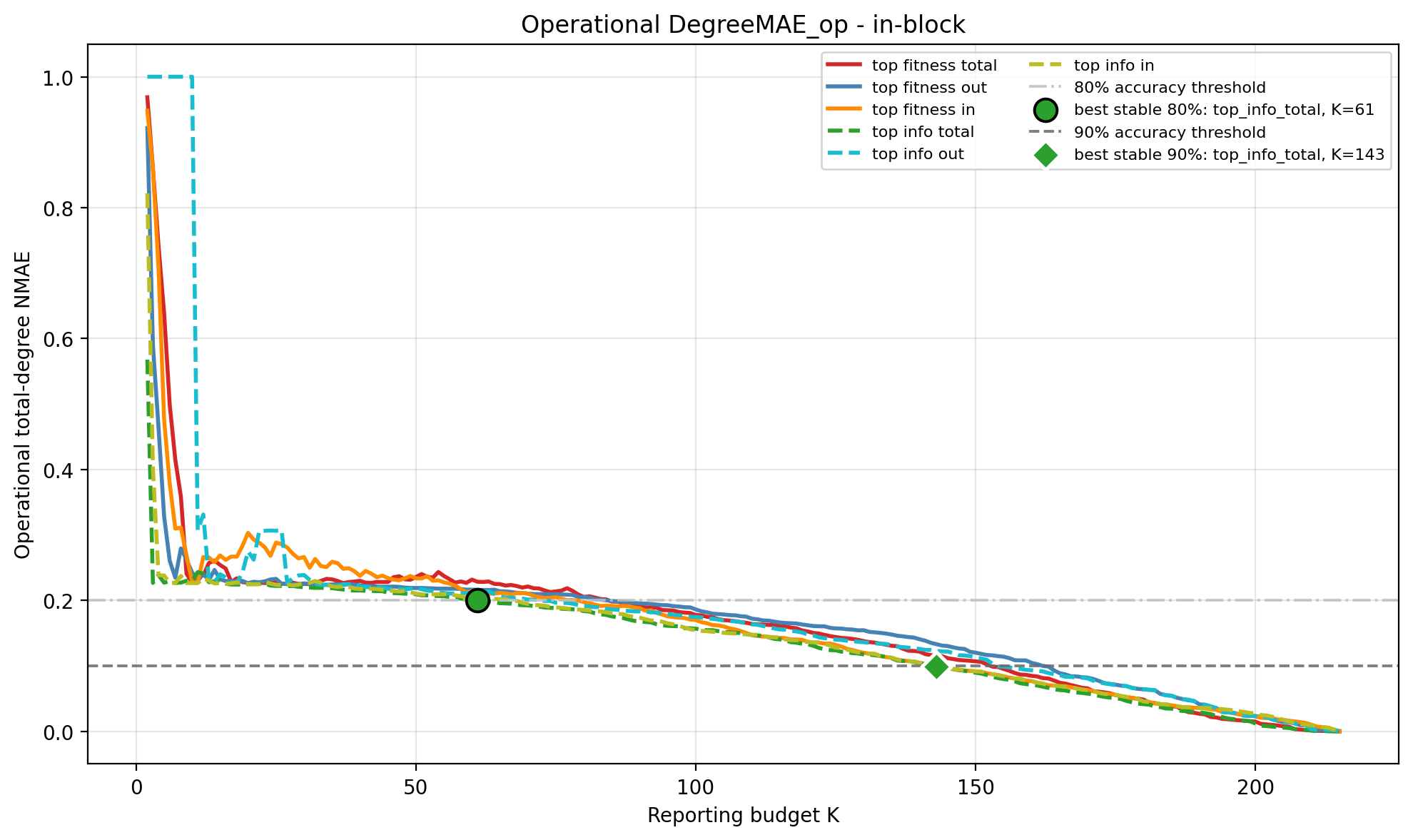}
\caption{$\mathrm{DegMAE}_{\mathrm{op}}$ under in-block reporting. Lower values mean higher operational degree-profile accuracy. The horizontal target lines correspond to 80\% and 90\% absolute accuracy.}
\label{fig:operational_degree_inblock}
\end{figure*}

\begin{figure*}[t]
\centering
\safeincludegraphics[width=0.82\textwidth]{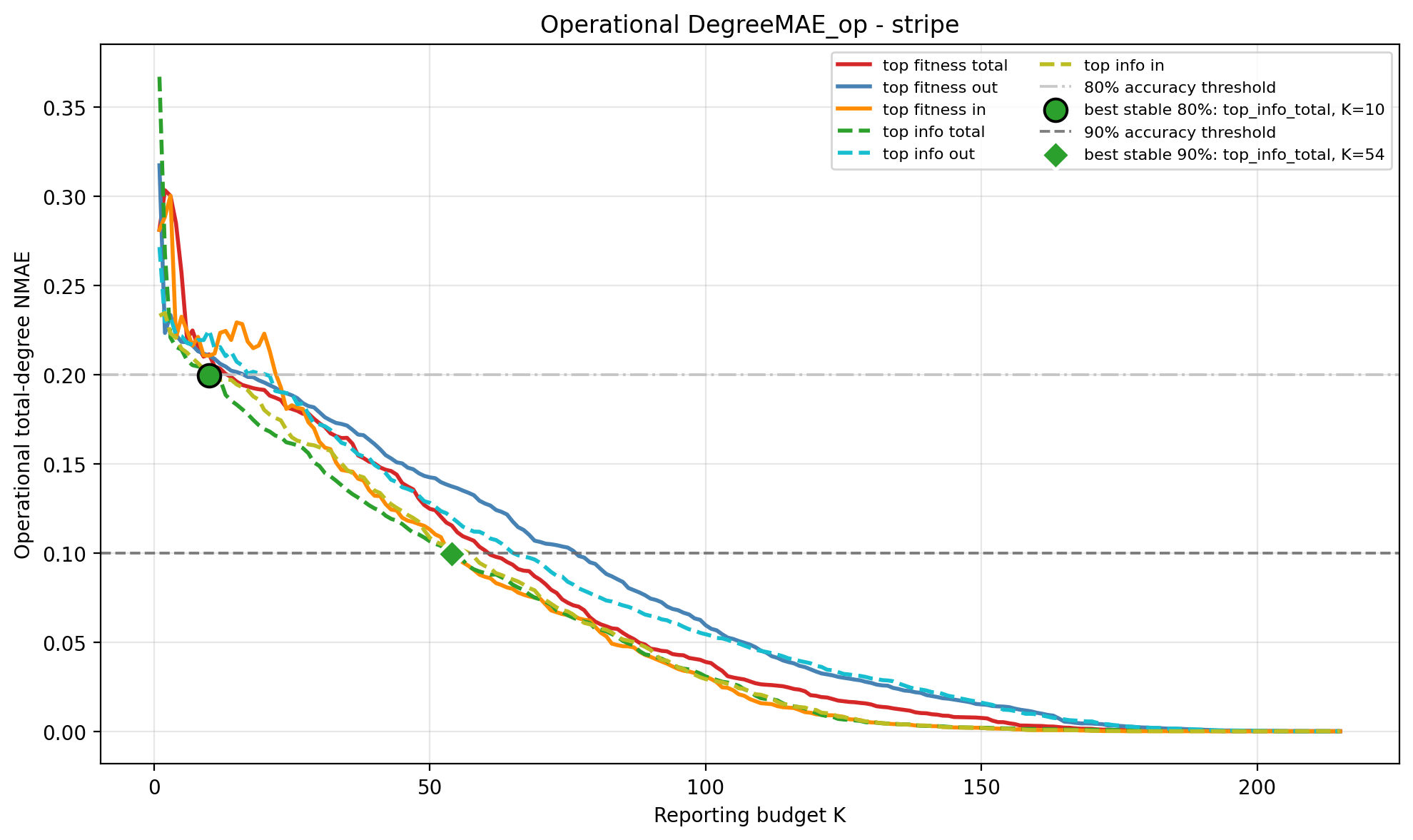}
\caption{$\mathrm{DegMAE}_{\mathrm{op}}$ under stripe reporting. Lower values mean higher operational degree-profile accuracy. The horizontal target lines correspond to 80\% and 90\% absolute accuracy.}
\label{fig:operational_degree_stripe}
\end{figure*}

Figures~\ref{fig:operational_degree_inblock} and~\ref{fig:operational_degree_stripe} are the main policy plots. They show $\mathrm{DegMAE}_{\mathrm{op}}$ for all deterministic policies. The curves answer a direct question: how much total-degree error remains in the network available to the policy maker after exact reports are combined with model-imputed hidden dyads? In-block reporting improves slowly because it only observes the internal block among reporting banks. Stripe reporting improves much faster because each selected bank reveals both incoming and outgoing dyads.
\subsection{Minimum reporting size for absolute operational accuracy}
\label{subsec:absolute_accuracy_thresholds}
Table~\ref{tab:best_absolute_accuracy} summarizes the best policy and minimum reporting size for the operational degree-accuracy thresholds. The table reports the best deterministic policy for each protocol and target. In the 1999 baseline this best-policy search selects the total Fisher-information ranking in both protocols and at both accuracy levels, which is why the subsequent reconstruction figures focus on this preferred policy. In-block reporting needs $K=61$ banks for $80\%$ operational degree accuracy and $K=143$ banks for $90\%$ accuracy. Stripe reporting needs only $K=10$ and $K=54$, respectively. This is the main policy result.
\begin{table}[tb]
\centering
\small
\renewcommand{\arraystretch}{1.12}
\begin{tabular*}{\columnwidth}{@{\extracolsep{\fill}}lcc@{}}
\toprule
Quantity & In-block & Stripe \\
\midrule
Metric & $\mathrm{DegMAE}_{\mathrm{op}}$ & $\mathrm{DegMAE}_{\mathrm{op}}$ \\
Best ranking rule & Total Fisher & Total Fisher \\
$K$ for 80\% accuracy & 61 & 10 \\
$K$ for 90\% accuracy & 143 & 54 \\
\bottomrule
\end{tabular*}
\caption{Minimum reporting size for operational total-degree accuracy. The 0.20 and 0.10 error thresholds correspond to 80\% and 90\% operational degree-profile accuracy, respectively. The table reports the best stable threshold across deterministic policies.}
\label{tab:best_absolute_accuracy}
\end{table}
The degree thresholds give the clearest policy message. To reach $80\%$ operational degree accuracy, stripe reporting with total Fisher-information ranking requires only $10$ reporting banks, while in-block reporting with the same ranking requires $61$. To reach $90\%$ accuracy, stripe reporting requires $54$ banks, while in-block reporting requires $143$. Stripe therefore saves $51$ reporting banks at the 80\% target and $89$ banks at the 90\% target. The reason is structural: stripe reporting observes all dyads incident to selected banks, so a small number of highly informative reporters can reveal a large fraction of the degree profile. This comparison is not only a comparison of the number of reporting institutions. At the 90\% target the two selected designs use almost the same number of dyads in the likelihood: $143\times142=20{,}306$ observed dyads for in-block reporting and $54\times53+2\times54\times161=20{,}250$ observed dyads for stripe reporting. Thus, at the 90\% target, the two protocols use nearly the same amount of dyadic evidence while arranging that evidence differently. Stripe places the observations in complete rows and columns rather than concentrating them inside a large internal block, thereby reaching the target with far fewer reporting institutions.
Table~\ref{tab:selected_budget_submetrics} reports all supplementary diagnostics currently used at these four selected reporting budgets: observed dyads, observed-dyad fraction, operational degree error, operational relative Brier improvement, hidden-region relative Brier improvement, aggregate link-count error, AUC, average precision, and total-degree Spearman correlation. The relative Brier improvements are positive in all four cases, meaning that the operational probabilities improve on the density-only Bernoulli null model. At the 80\% degree target, the operational relative Brier improvement is about $0.51$ for in-block reporting and $0.50$ for stripe reporting; at the 90\% target it increases to about $0.80$ and $0.76$, respectively. The hidden-region value is lower, as expected, because it evaluates only imputed dyads rather than the mixture of exact observations and imputations. Link-count calibration is also informative but should be interpreted as an aggregate diagnostic: for example, stripe reporting at $K=10$ already reaches 80\% degree accuracy but has a $6.66\%$ link-count error, whereas both 90\% degree cases have link-count error below $2\%$. The AUC, average precision, and degree Spearman values confirm that the selected operational networks are also well ranked at the dyad level and strongly aligned with the true degree profile. Importantly, the diagnostics are similar within each degree target even though the reporting burdens are very different: at the 90\% target, for example, in-block and stripe reporting have almost identical observed-dyad fractions, similar degree errors, similar link-count errors, and high ranking scores, but stripe obtains this performance with 54 reporting banks rather than 143.

\begin{table}[tb]
\centering
\scriptsize
\renewcommand{\arraystretch}{1.10}
\begin{tabular*}{\columnwidth}{@{\extracolsep{\fill}}lrrrr@{}}
\toprule
& \multicolumn{2}{c}{In-block} & \multicolumn{2}{c}{Stripe} \\
\cmidrule(lr){2-3}\cmidrule(lr){4-5}
Quantity & 80\% & 90\% & 80\% & 90\% \\
\midrule
$K$ & 61 & 143 & 10 & 54 \\
Observed dyads & 3,660 & 20,306 & 4,190 & 20,250 \\
Observed fraction & 0.080 & 0.441 & 0.091 & 0.440 \\
$\mathrm{DegMAE}_{\mathrm{op}}$ & 0.1999 & 0.0989 & 0.1994 & 0.0994 \\
$\mathrm{RBI}_{\mathrm{op}}$ & 0.5103 & 0.7969 & 0.4987 & 0.7639 \\
$\mathrm{RBI}_{\mathcal H}$ & 0.4680 & 0.6365 & 0.4485 & 0.5783 \\
$\mathrm{RelErr}_{L,\mathrm{op}}$ & 0.0282 & 0.0190 & 0.0666 & 0.0154 \\
AUC & 0.928 & 0.987 & 0.927 & 0.982 \\
AP & 0.842 & 0.971 & 0.834 & 0.962 \\
$\rho_k$ & 0.900 & 0.962 & 0.905 & 0.967 \\
\bottomrule
\end{tabular*}
\caption{Supplementary diagnostics at the four reporting budgets selected by operational total-degree accuracy. Observed fraction is $|\mathcal O_K|/[N(N-1)]$. RBI is the relative Brier improvement over the density-only null model; $\mathrm{RBI}_{\mathcal H}$ evaluates only hidden dyads; $\rho_k$ is the Spearman correlation between true and operational total degrees. These quantities are submetrics, not threshold criteria.}
\label{tab:selected_budget_submetrics}
\end{table}

\subsection{Operational network reconstruction at the selected budgets}
\label{subsec:network_reconstruction}
\begin{figure*}[!t]
\centering
\subfloat[In-block, $K=61$, 80\%.]{\safeincludegraphics[width=0.48\textwidth]{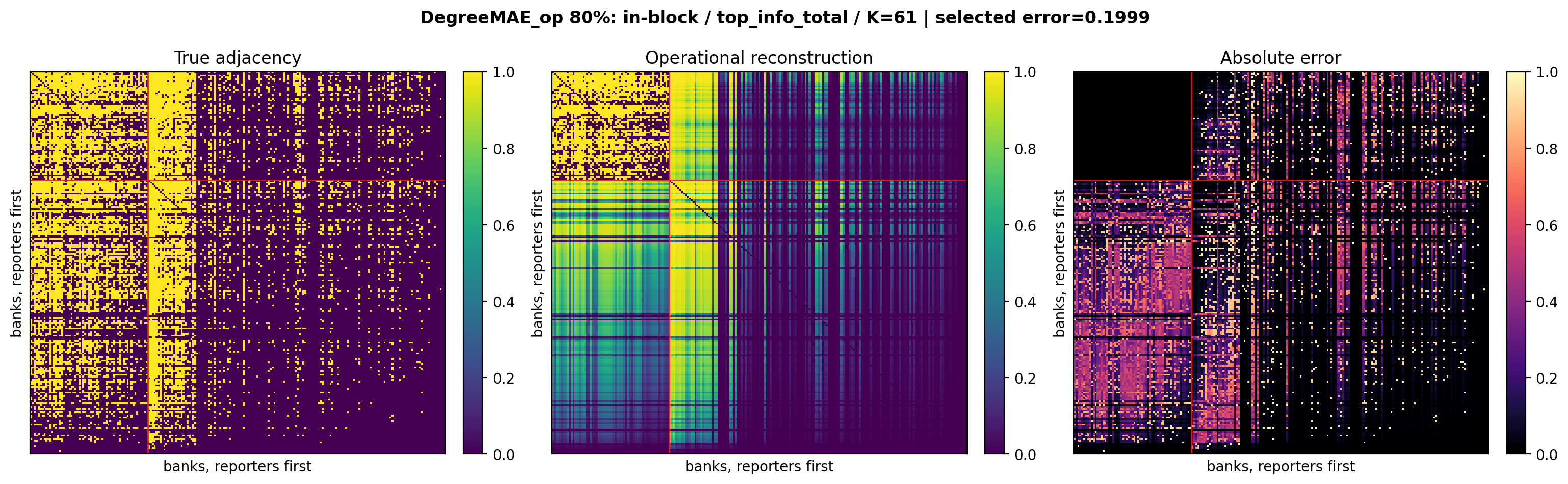}}
\hfill
\subfloat[Stripe, $K=10$, 80\%.]{\safeincludegraphics[width=0.48\textwidth]{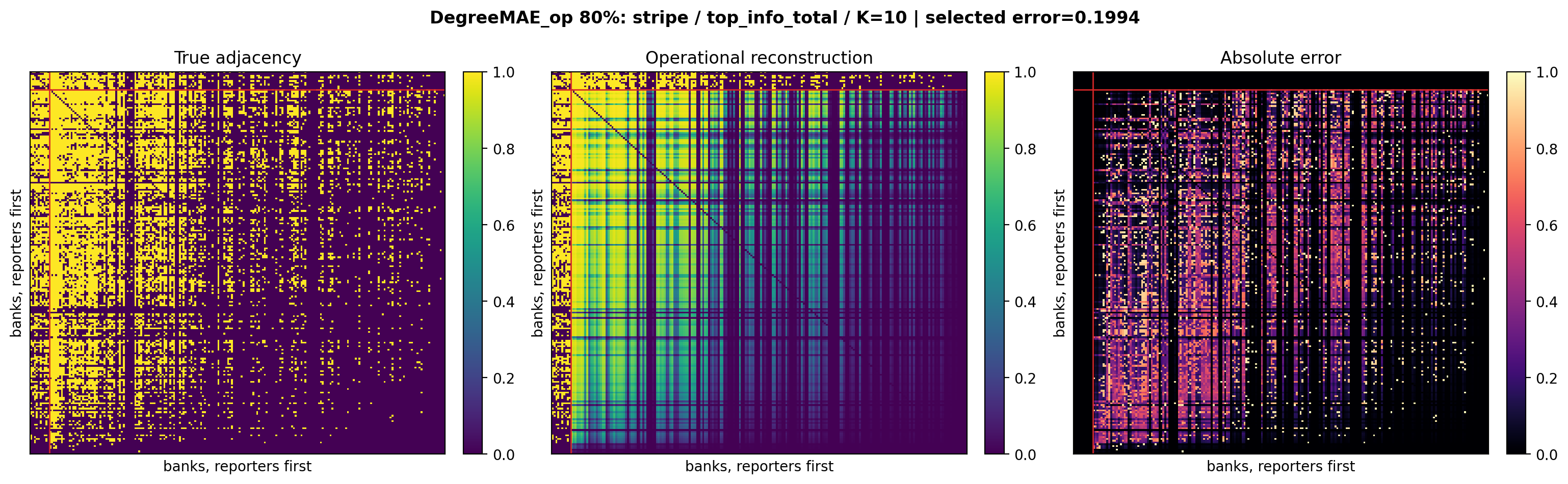}}
\\[-0.35em]
\subfloat[In-block, $K=143$, 90\%.]{\safeincludegraphics[width=0.48\textwidth]{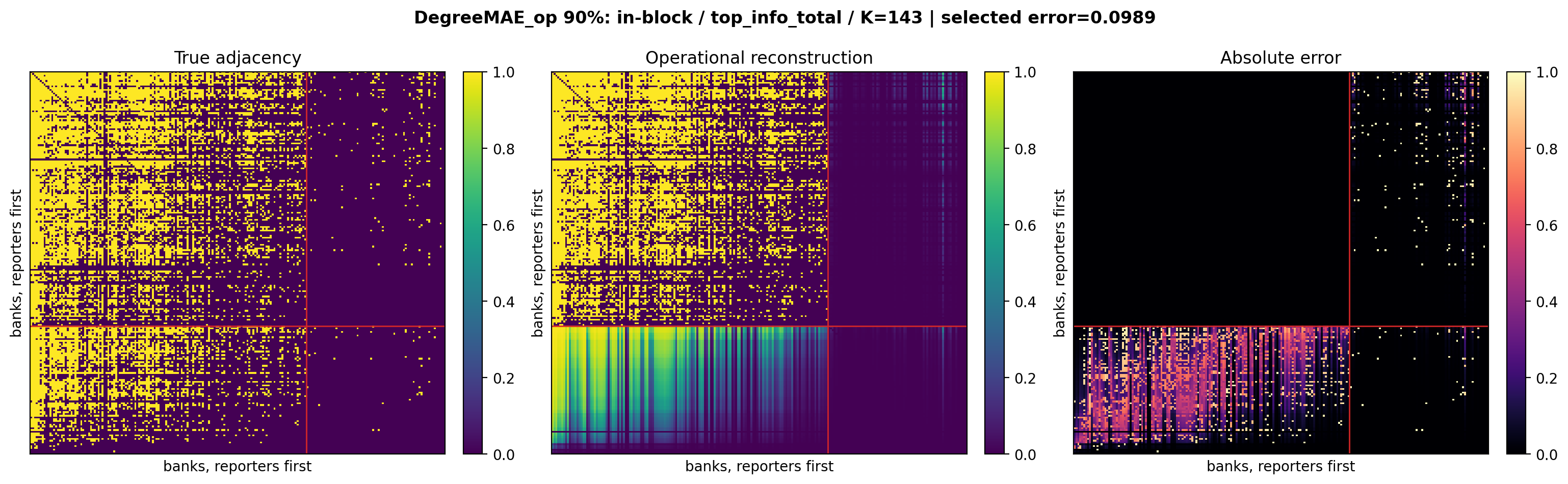}}
\hfill
\subfloat[Stripe, $K=54$, 90\%.]{\safeincludegraphics[width=0.48\textwidth]{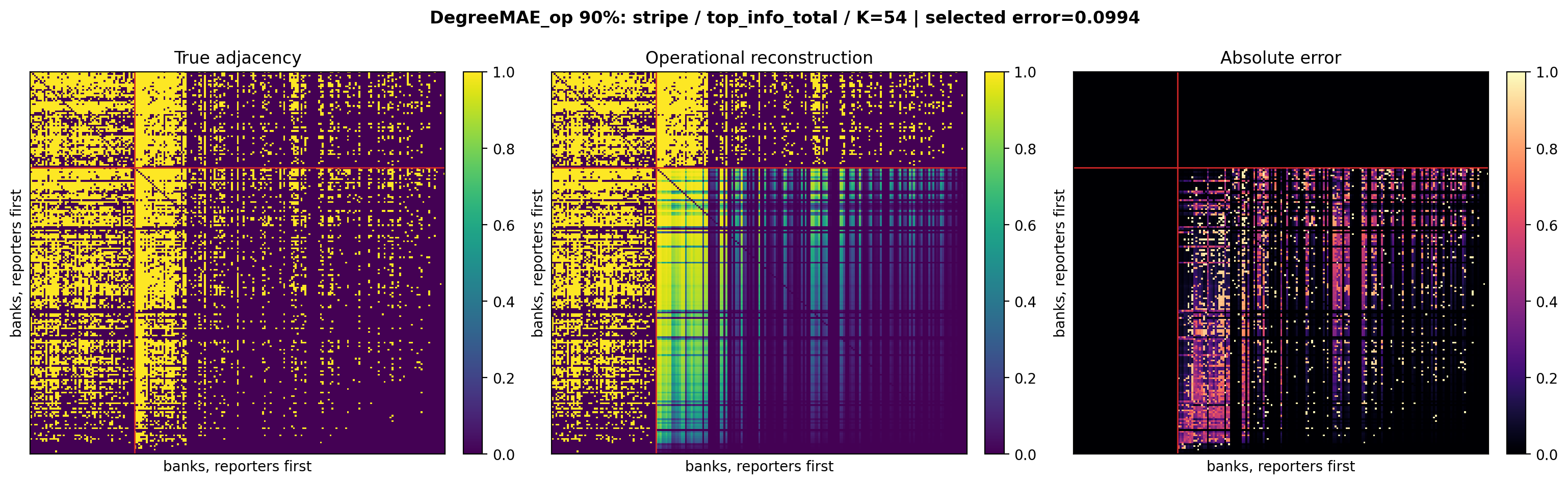}}
\\[0.15em]
\subfloat[Fixed-order operational reconstructions.]{\safeincludegraphics[width=0.47\textwidth]{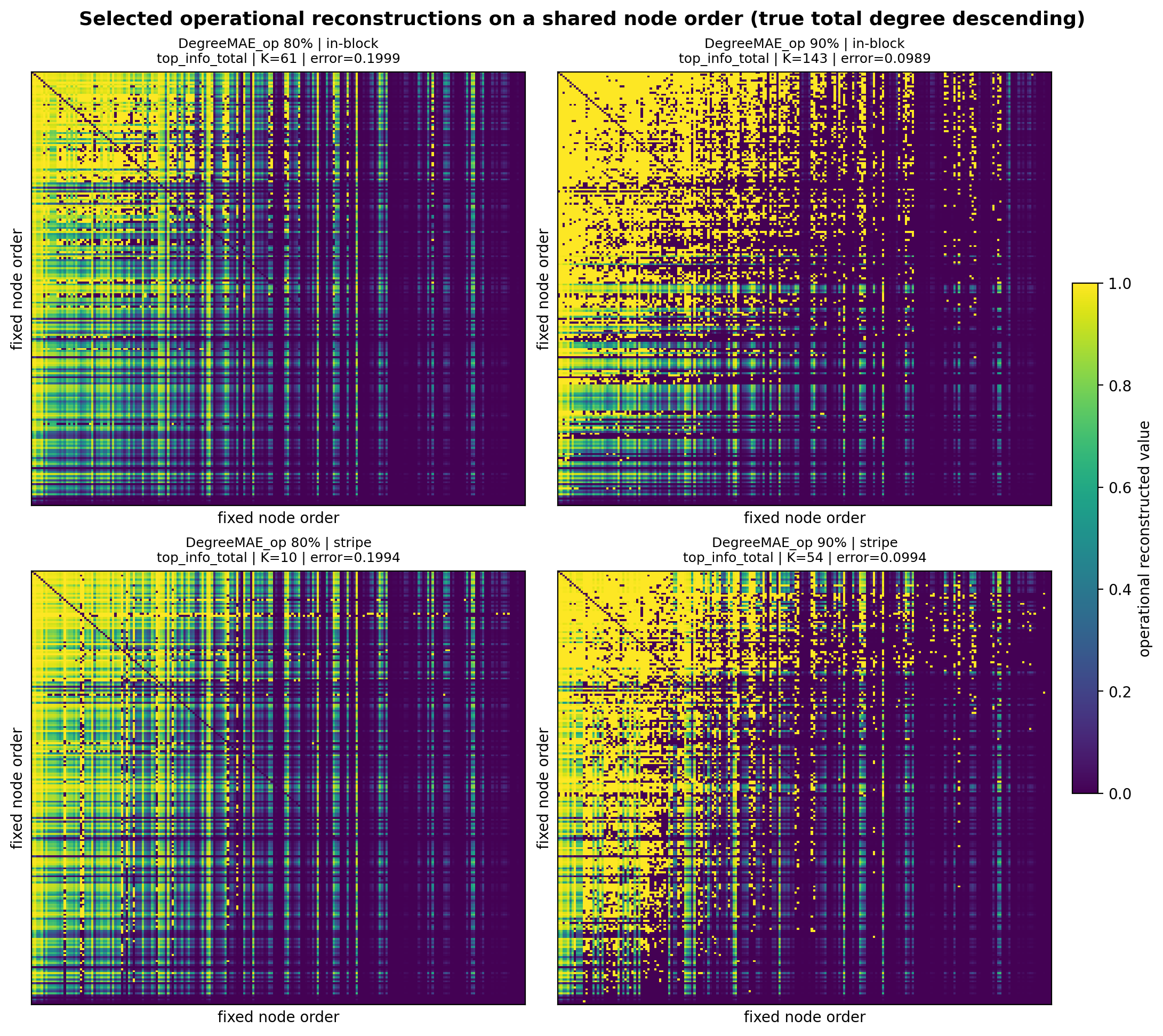}}
\hfill
\subfloat[Fixed-order absolute reconstruction errors.]{\safeincludegraphics[width=0.47\textwidth]{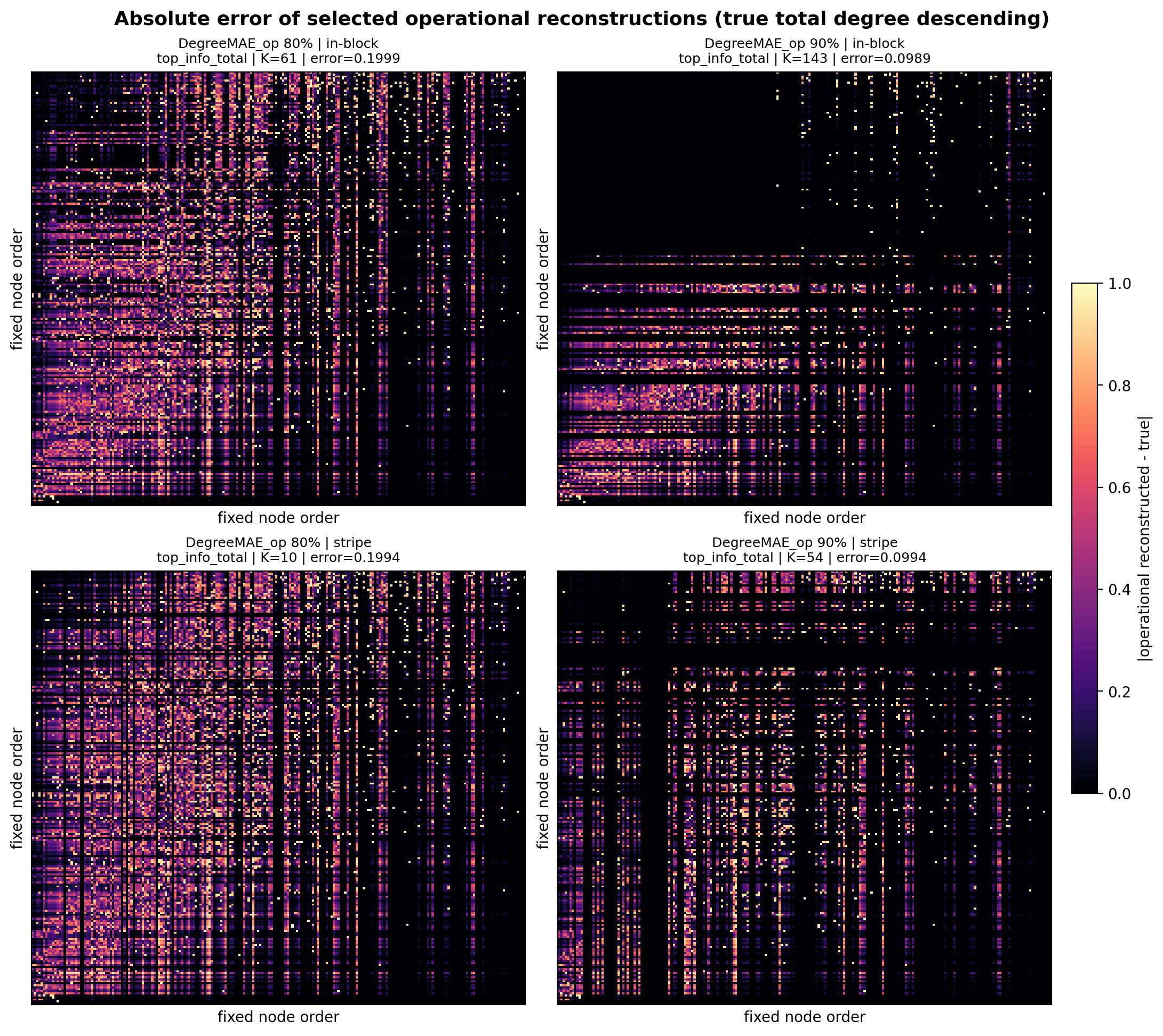}}
\caption{Operational reconstruction at the selected reporting budgets. Panels (a)--(d) use reporter-first ordering to display the observed reporting geometry at the 80\% and 90\% degree-accuracy thresholds. Panels (e) and (f) use the same fixed node order, sorted by total directed fitness, to compare the four operational reconstructions and their absolute errors side by side.}
\label{fig:reconstruction_overview}
\end{figure*}

Figure~\ref{fig:reconstruction_overview}(a)--(d) shows the reporter-first operational reconstruction matrices for the four main degree cases: in-block and stripe at $80\%$ and $90\%$ operational degree accuracy. The matrices use reporter-first ordering, so the observed block or stripe is visually clear. The middle panel of each reconstruction is the expected operational matrix, not a random binary draw. Reported dyads are exact; hidden dyads are fitted probabilities. Because reporter-first ordering differs across cases, panels~(e) and~(f) place all four cases on one common node order, sorted by total directed fitness: panel~(e) compares the operational reconstructions and panel~(f) shows the corresponding absolute reconstruction errors. The paired panels make the remaining uncertainty directly comparable across protocols and accuracy targets.

\begin{figure*}[!t]
\centering
\subfloat[In-block, $K=61$, 80\%.]{\safeincludegraphics[width=0.48\textwidth]{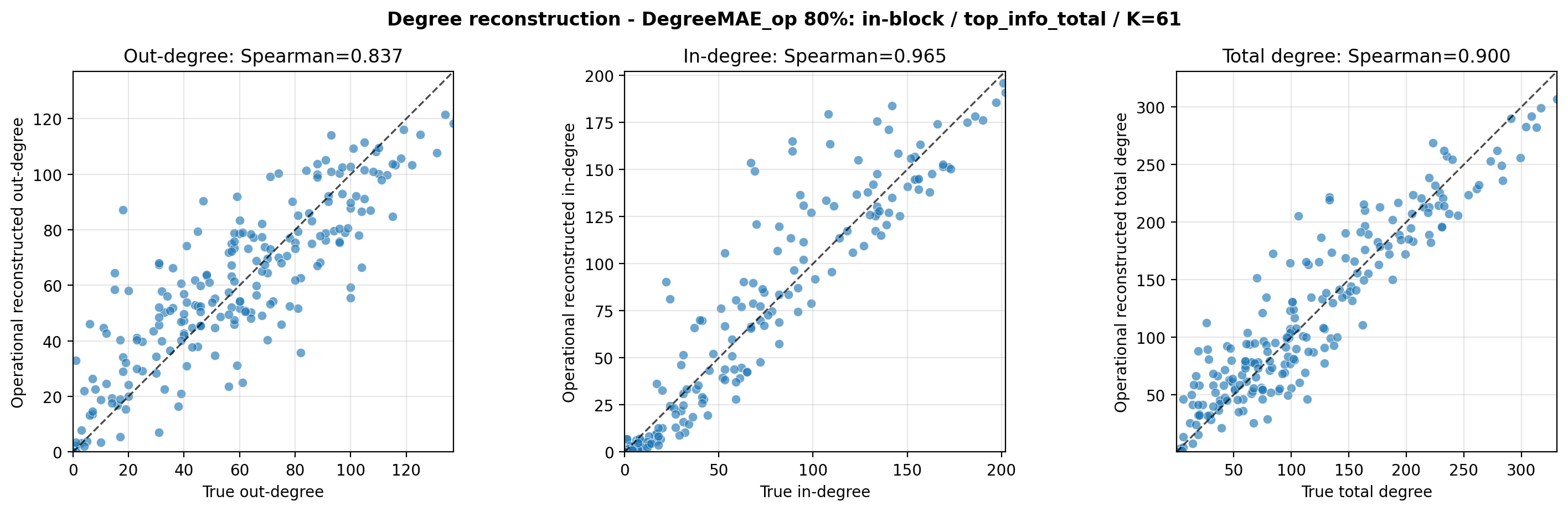}}
\hfill
\subfloat[Stripe, $K=10$, 80\%.]{\safeincludegraphics[width=0.48\textwidth]{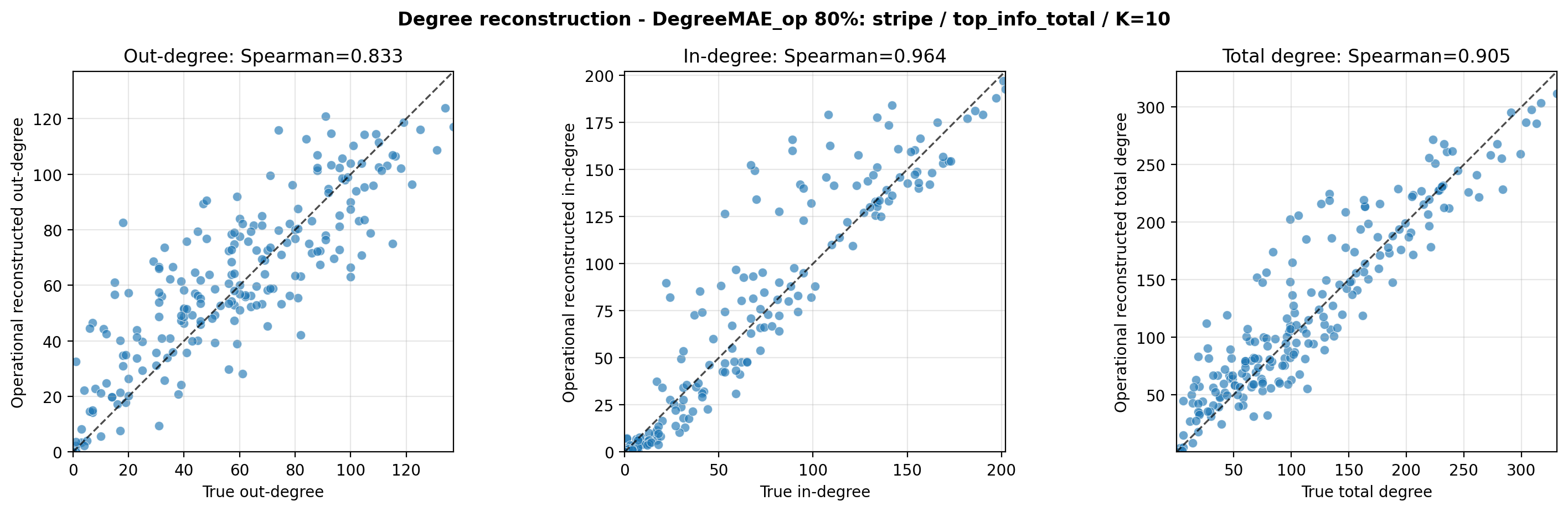}}
\\[-0.35em]
\subfloat[In-block, $K=143$, 90\%.]{\safeincludegraphics[width=0.48\textwidth]{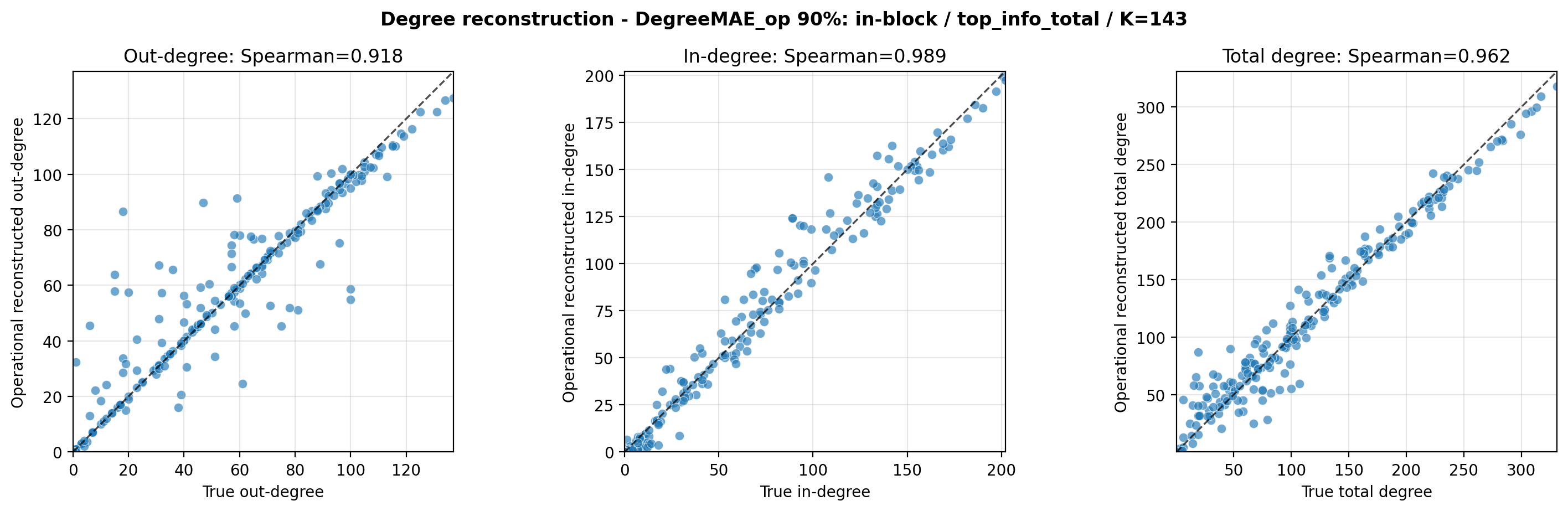}}
\hfill
\subfloat[Stripe, $K=54$, 90\%.]{\safeincludegraphics[width=0.48\textwidth]{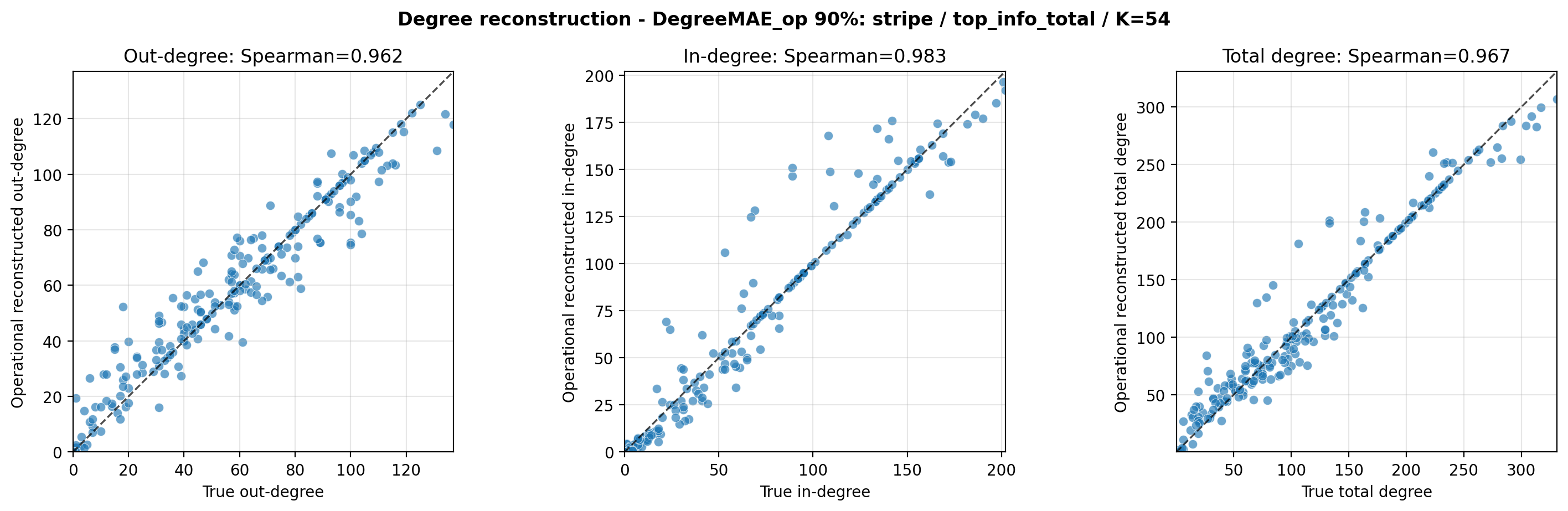}}
\caption{Degree-profile diagnostics for the same four selected reporting budgets. Each panel compares true and operational out-, in-, and total-degree profiles.}
\label{fig:reconstruction_errors_degrees}
\end{figure*}

Figure~\ref{fig:reconstruction_errors_degrees}(a)--(d) compares true and operational reconstructed degree profiles for the same four cases. The stripe cases align more closely with the diagonal at much smaller $K$, whereas in-block reaches comparable degree accuracy only when $K$ is large enough to cover a substantial share of the market.

\raggedbottom
\subsection{Directional heterogeneity and Fisher-information reporting priorities}
\label{subsec:who_should_report}
\begin{figure}[htbp]
\centering
\safeincludegraphics[width=\columnwidth]{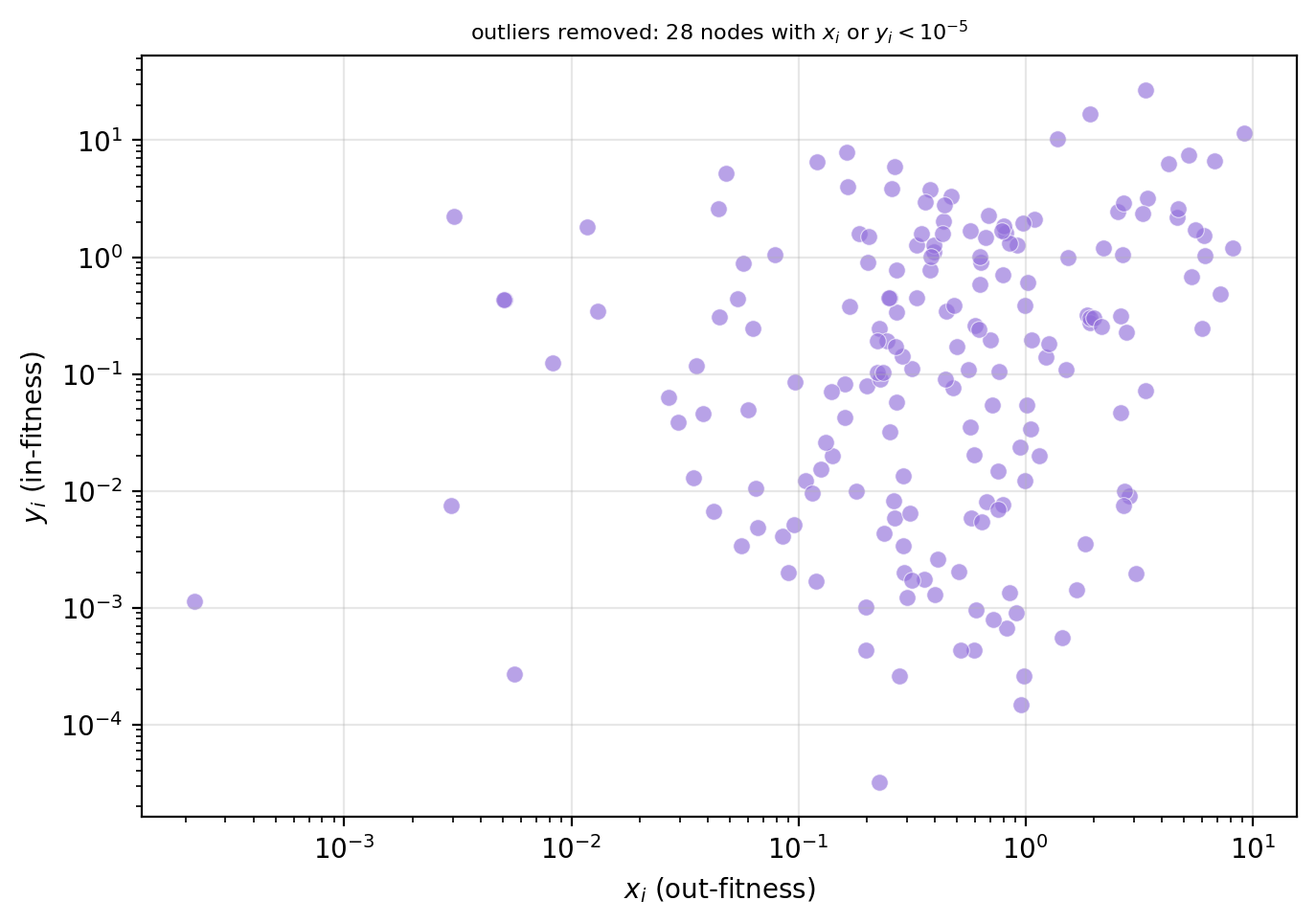}
\caption{Out-fitness $x_i$ versus in-fitness $y_i$. The two sides of activity are not interchangeable.}
\label{fig:fitness_x_y}
\end{figure}

\begin{figure*}[t]
    \centering
    \subfloat[$I^{\mathrm{out}}$ vs. $I^{\mathrm{in}}$.]{\safeincludegraphics[width=0.31\textwidth]{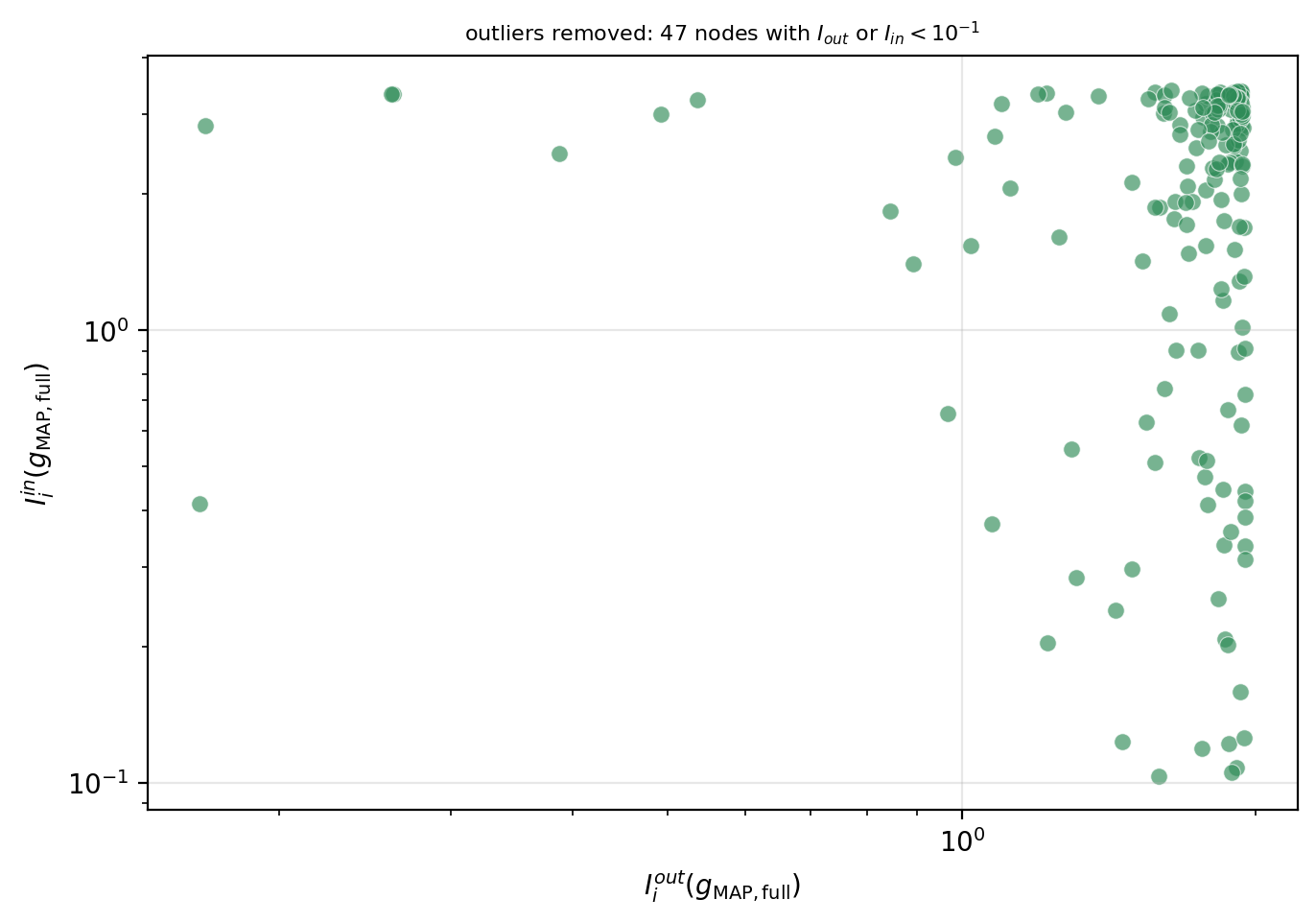}}
    \hfill
    \subfloat[$x_i$ vs. $I_i^{\mathrm{out}}$.]{\safeincludegraphics[width=0.31\textwidth]{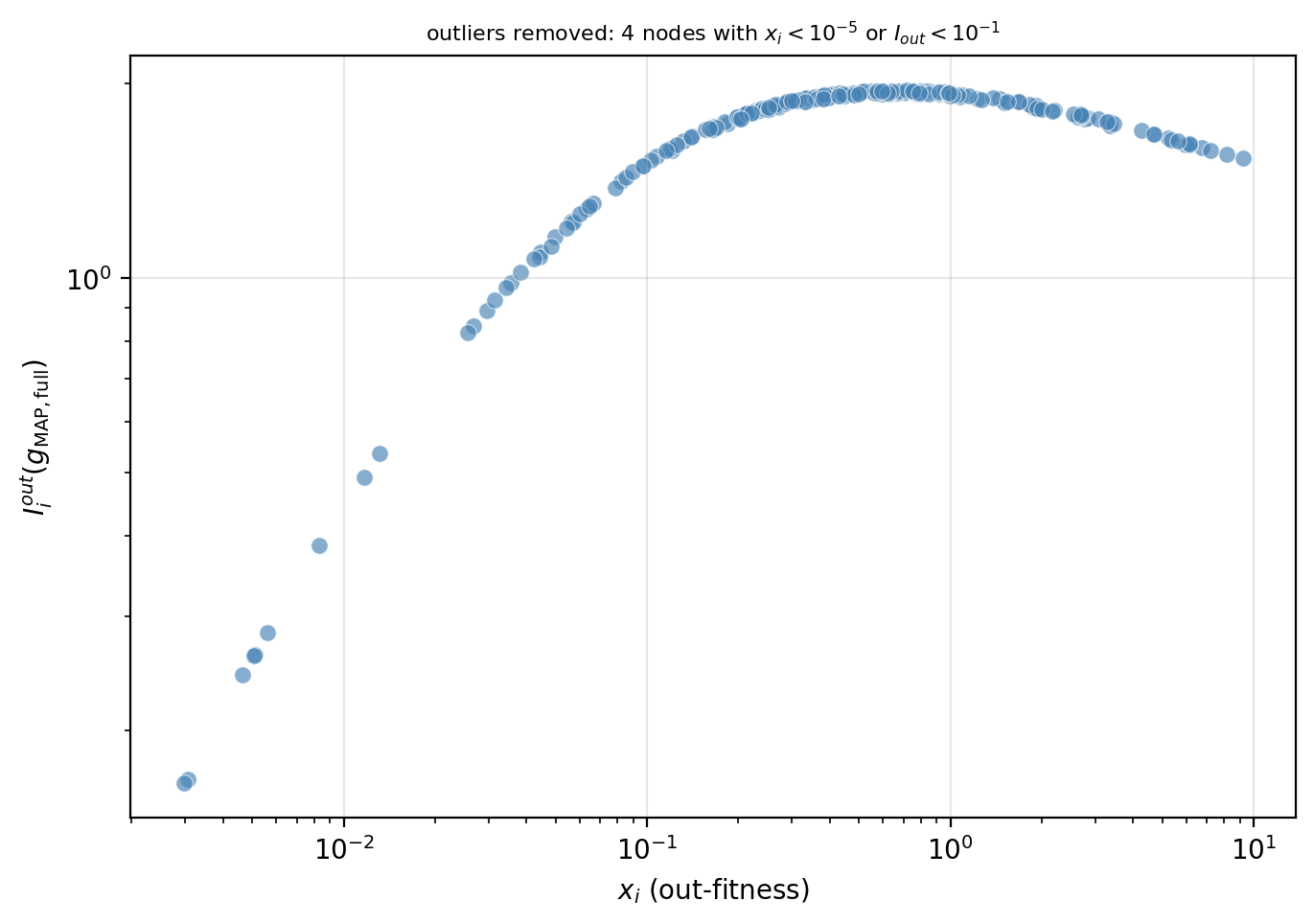}}
    \hfill
    \subfloat[$y_i$ vs. $I_i^{\mathrm{in}}$.]{\safeincludegraphics[width=0.31\textwidth]{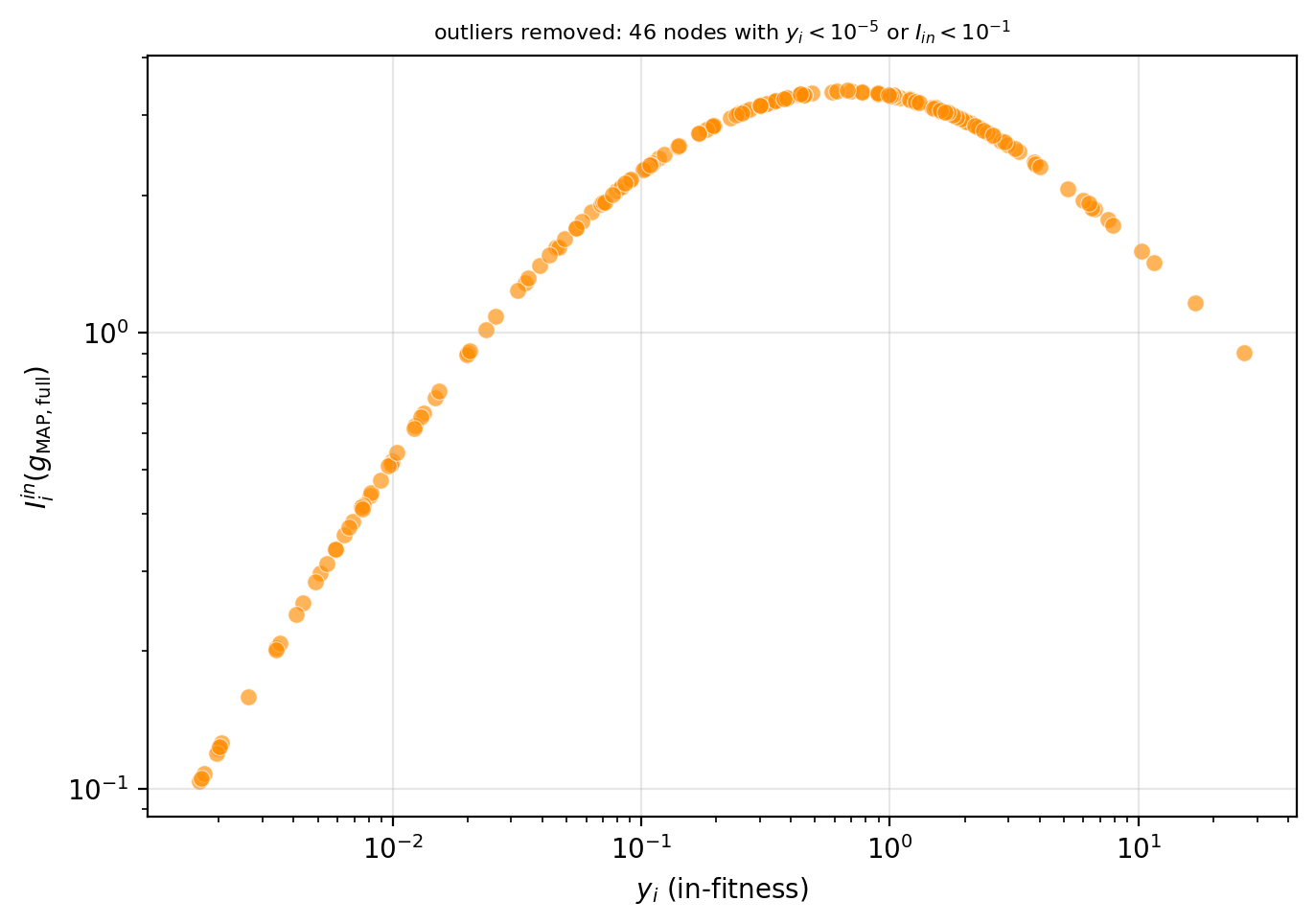}}
    \\[-0.2em]
    \subfloat[Out-degree vs. total information.]{\safeincludegraphics[width=0.31\textwidth]{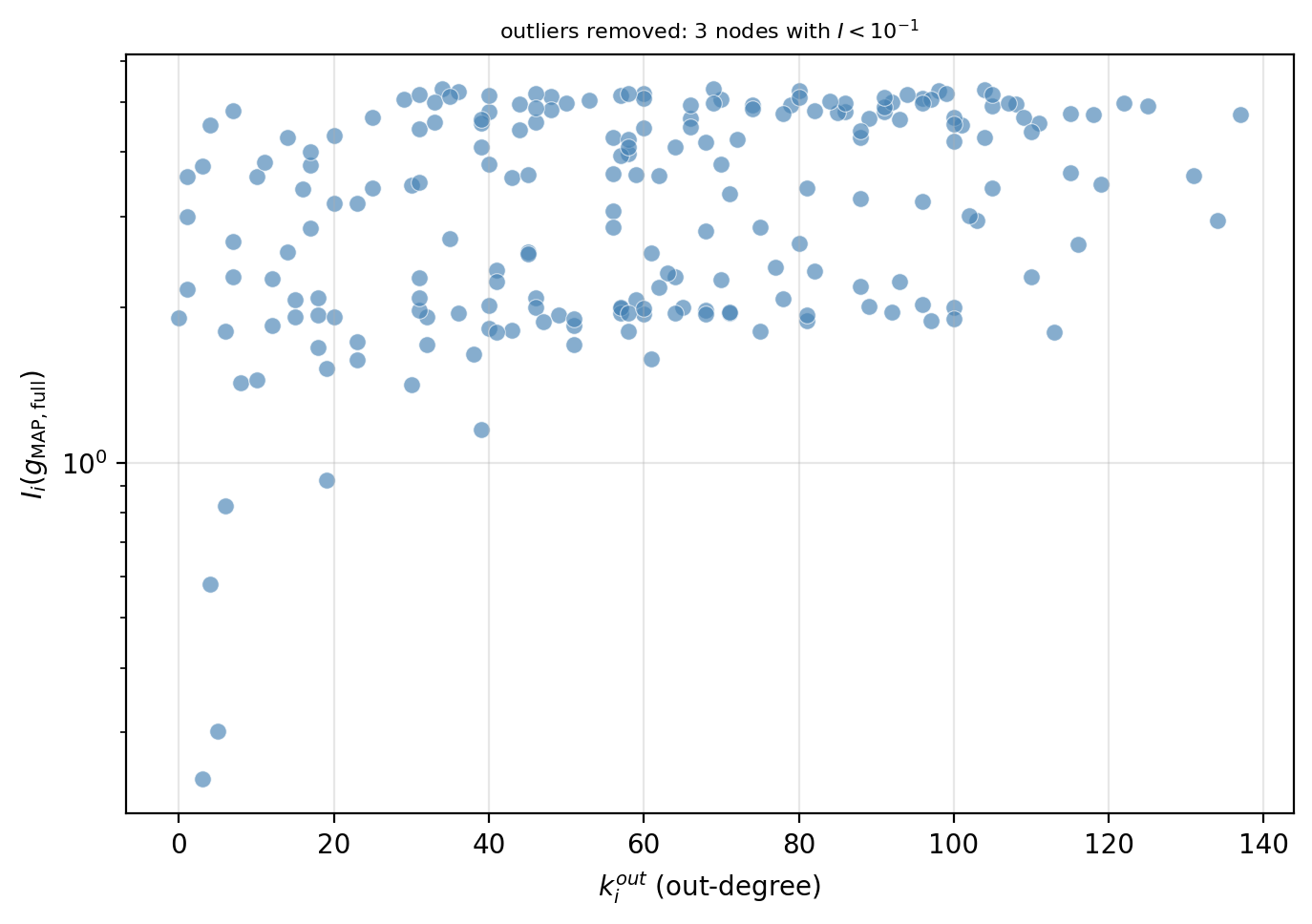}}
    \hfill
    \subfloat[In-degree vs. total information.]{\safeincludegraphics[width=0.31\textwidth]{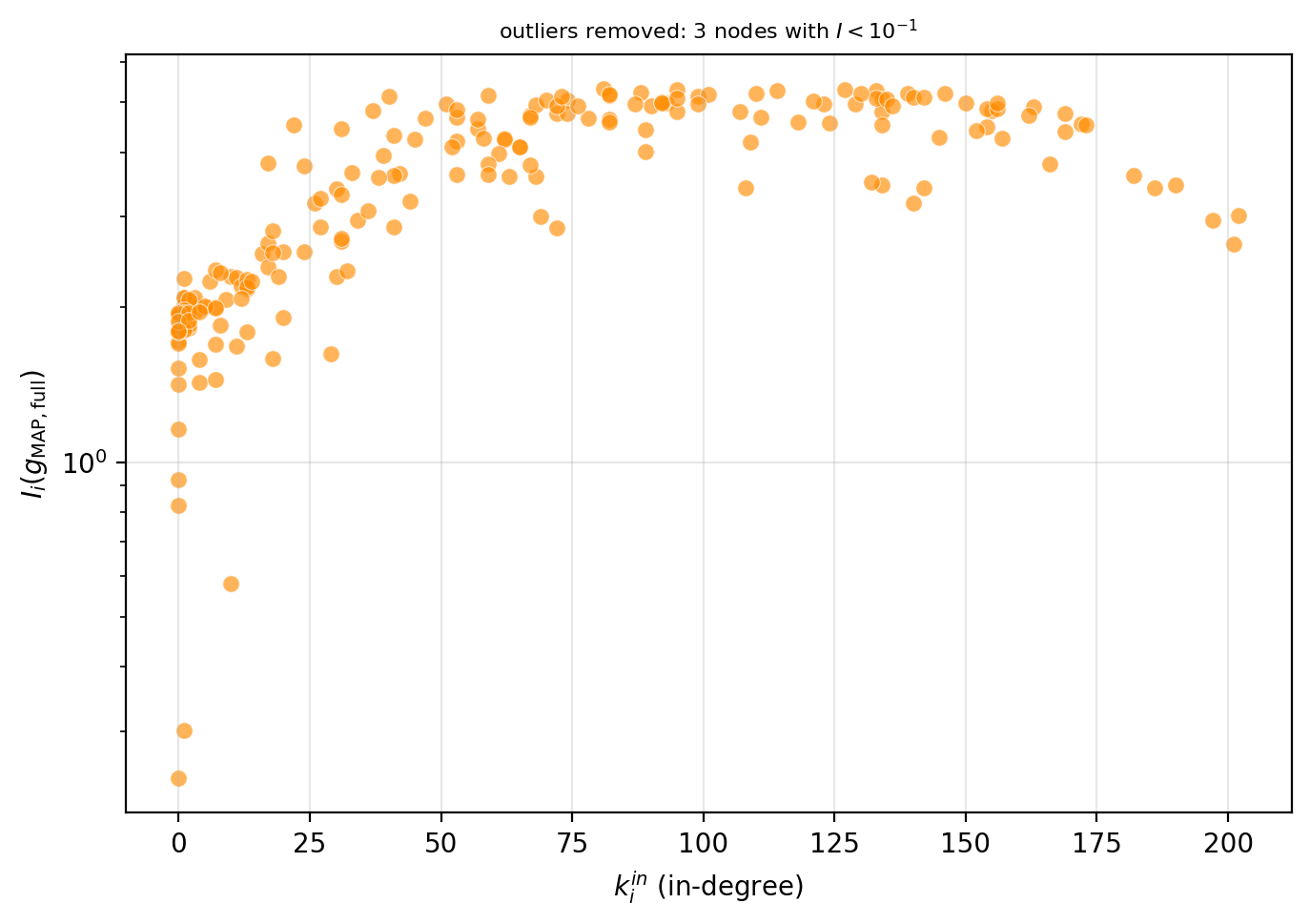}}
    \hfill
    \subfloat[Total degree vs. total information.]{\safeincludegraphics[width=0.31\textwidth]{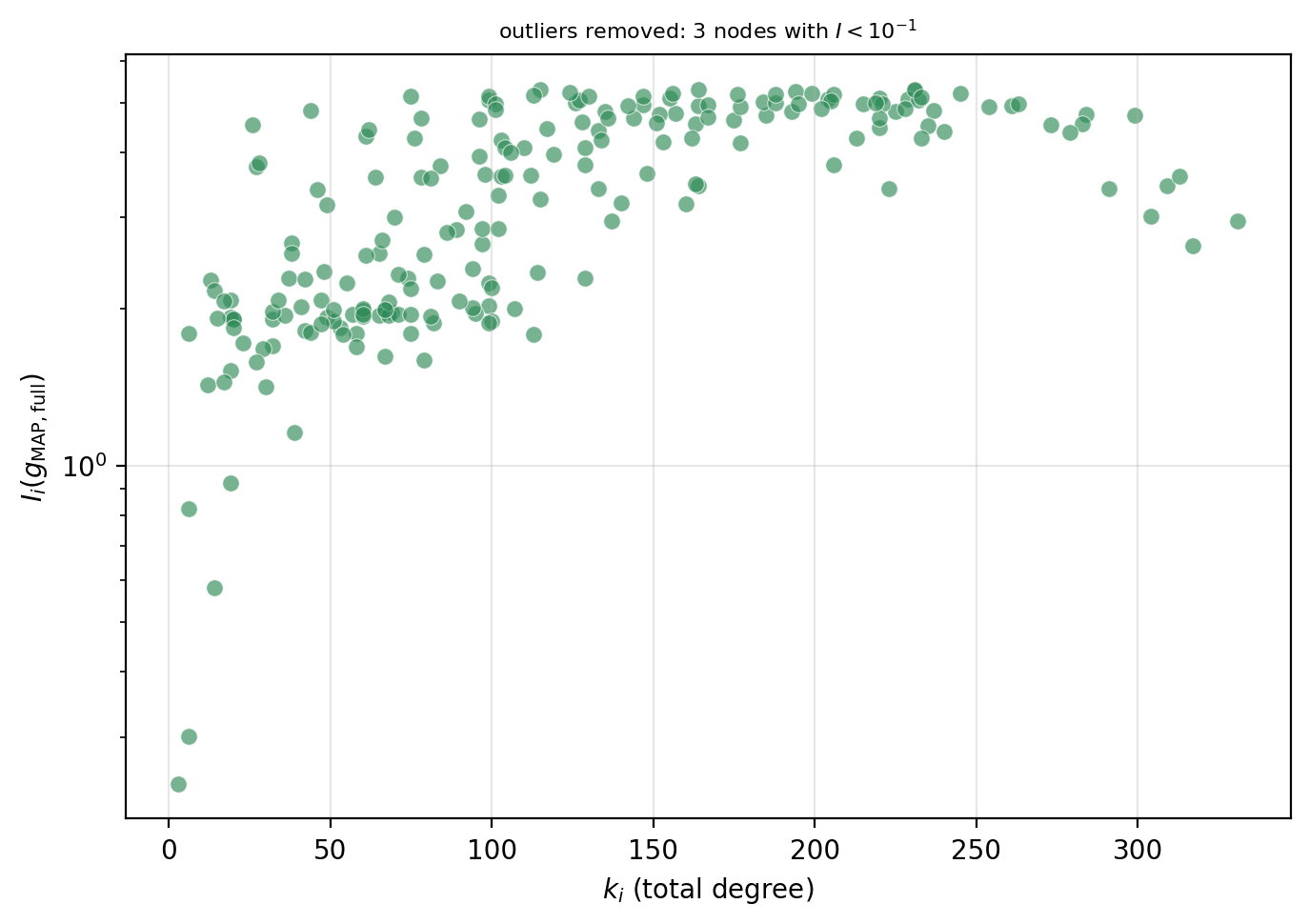}}
    \\[-0.2em]
    \subfloat[Out-degree vs. out-information.]{\safeincludegraphics[width=0.31\textwidth]{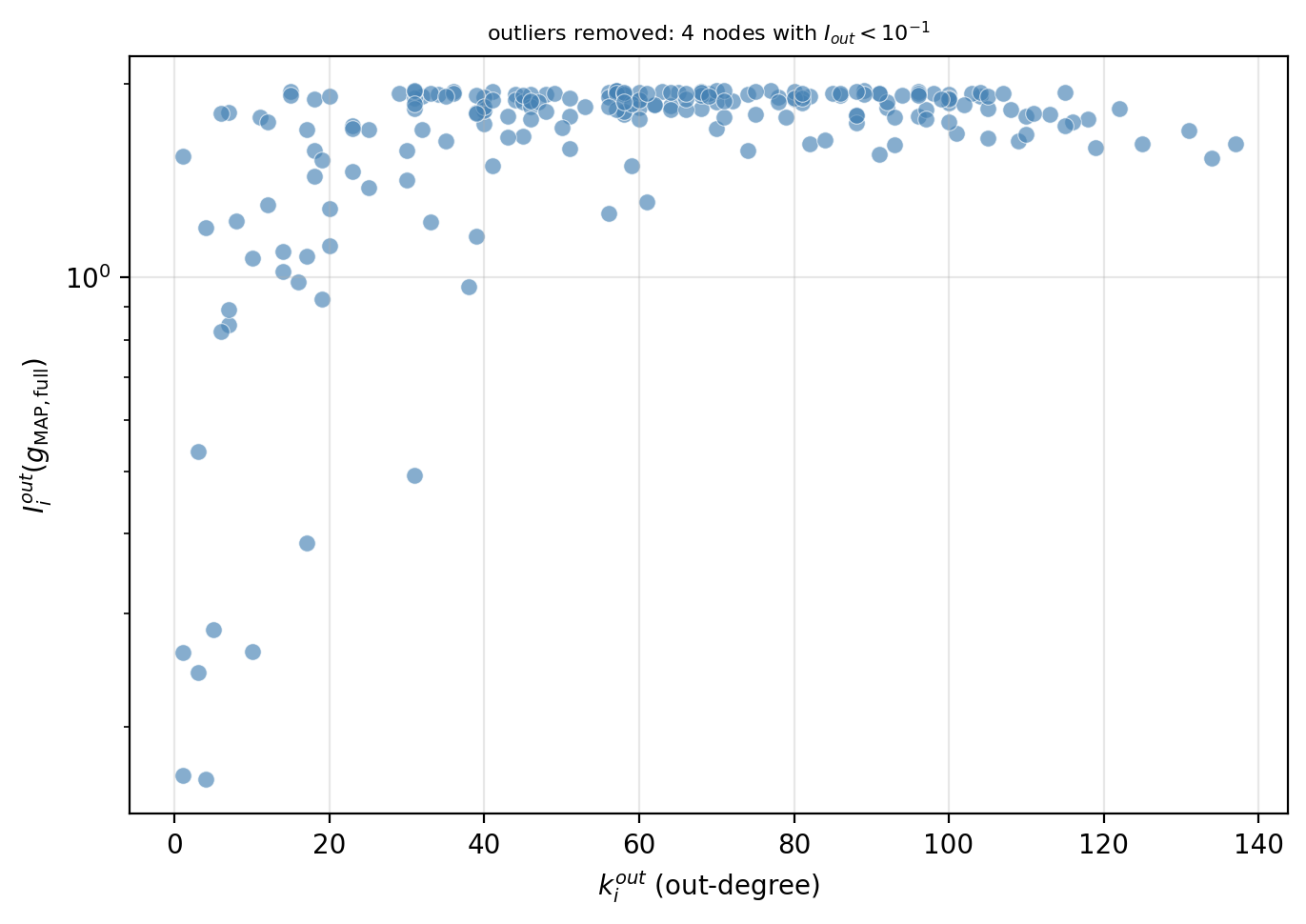}}
    \hfill
    \subfloat[In-degree vs. in-information.]{\safeincludegraphics[width=0.31\textwidth]{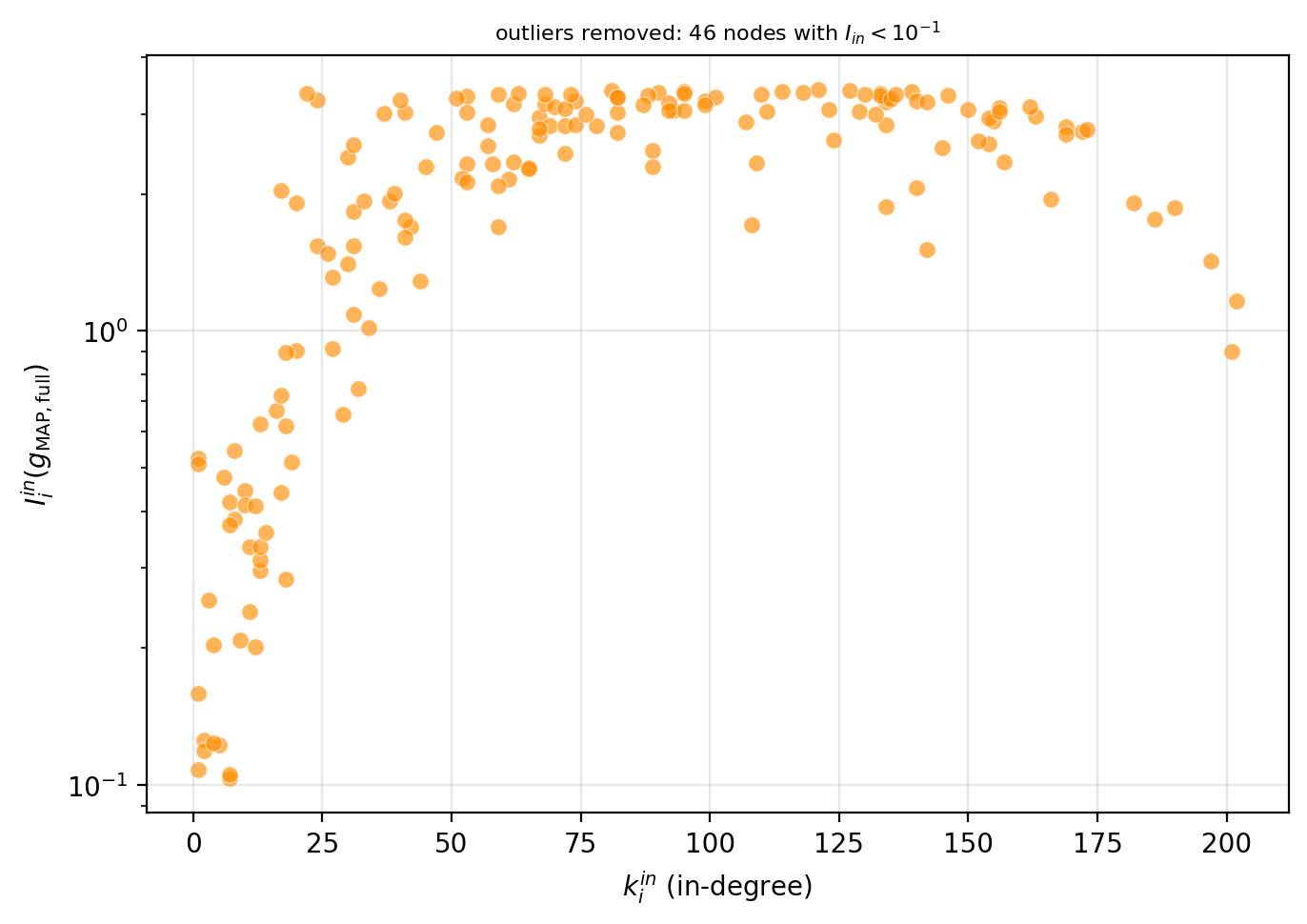}}
    \hfill
    \subfloat[Realized out-degree vs. in-degree.]{\safeincludegraphics[width=0.31\textwidth]{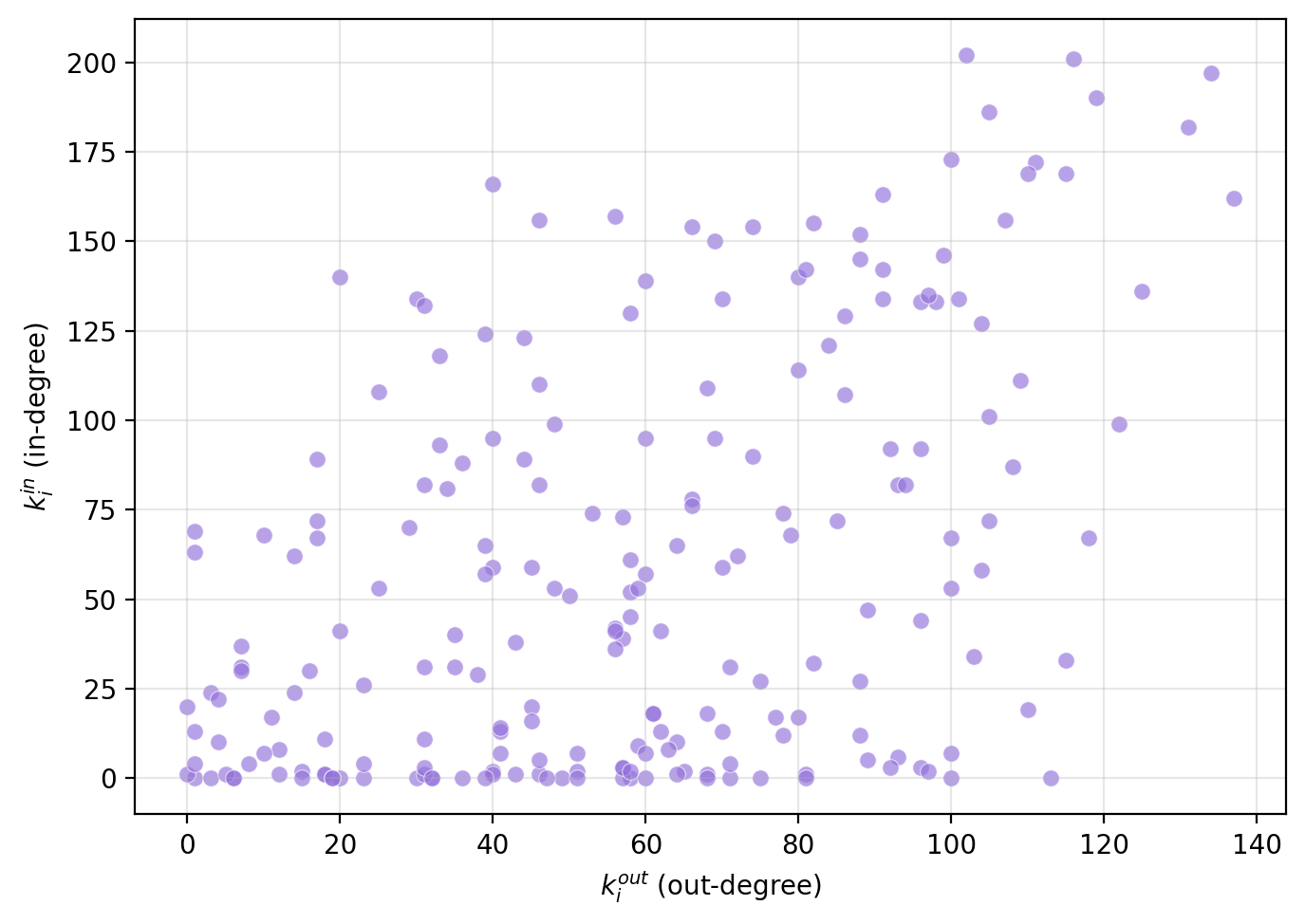}}
    \caption{Fisher-information and degree diagnostics. Panels (a)--(c) show the directional decomposition of Fisher information at $g_{\mathrm{MAP},\mathrm{full}}$; panels (d)--(f) relate total Fisher information to realized degree; panels (g)--(i) show the directional degree-information relationships.}
    \label{fig:fisher_degree_diagnostics}
\end{figure*}

The final theoretical issue is directionality. A bank that is informative as a lender need not be equally informative as a borrower. Figure~\ref{fig:fitness_x_y} shows the empirical relationship between out-fitness $x_i$ and in-fitness $y_i$ in the 1999 e-MID network. The two variables are not interchangeable. Most banks are clustered in a moderate range, but there are visible outliers and a more concentrated incoming side. This asymmetry is also reflected in the descriptive statistics reported in Section~\ref{subsec:fitness_covariates}.
Figure~\ref{fig:fisher_degree_diagnostics}(a)--(c) translates the activity asymmetry into Fisher information. The relationship between $I_i^{\mathrm{out}}$ and $I_i^{\mathrm{in}}$ is dispersed, showing that banks are not necessarily equally informative on both sides of the market. The $x_i$--$I_i^{\mathrm{out}}$ and $y_i$--$I_i^{\mathrm{in}}$ panels also show the nonlinear nature of the information criterion. Very high fitness does not mechanically imply proportionally higher information because the dyad-level information term contains the factor $(1+gx_iy_j)^{-2}$. Information is therefore largest for dyads that are sensitive to changes in $g$, not simply for the largest activity values. This is the key theoretical distinction behind the proposed ranking: an informative bank is not necessarily the largest bank, but the bank whose outgoing and incoming dyads have high expected curvature for the likelihood of the density parameter.

Figure~\ref{fig:fisher_degree_diagnostics}(d)--(f) connects total Fisher information to realized network position. Total information is strongly associated with degree for banks in the dense part of the network, especially once degree is above the low-activity tail. The relationship is not perfectly linear, which is expected because information is computed from model sensitivity rather than from realized degree alone. Nevertheless, the panels show that total Fisher information tends to select banks that are structurally relevant for reconstructing the main connectivity profile. Panels~(g)--(i) provide the directional counterpart. Out-degree aligns with outgoing information, and in-degree aligns with incoming information, but the realized out-degree and in-degree of banks are not identical. This supports the use of separate outgoing and incoming reporting rankings as diagnostic policies.

\Needspace{12\baselineskip}
The policy conclusion is therefore twofold. For a general reconstruction objective, the empirical threshold results favor total Fisher information under stripe reporting because it combines both market sides. If the objective is operational total-degree reconstruction of the directed network, the absolute accuracy results show that stripe reporting combined with total Fisher-information ranking is the preferred design in this empirical setting. If the objective is one-sided, such as monitoring lending exposures or borrowing dependence, the outgoing and incoming information rankings provide interpretable alternatives. In either case, the evidence argues against collapsing the reporting problem into an undirected centrality ranking without first examining lender--borrower asymmetry.

\subsection{Rolling lagged-fitness robustness across years}
\label{subsec:rolling_lagged_robustness}
After the detailed 1999 reconstruction analysis, we test whether the reporting-design conclusion is stable out of sample. To address the ex-ante nature of reporting design, we run a rolling lagged-fitness robustness experiment over all adjacent yearly windows available in the data. For each target year $t=2000,\ldots,2012$, bank rankings are computed from aggregate directed activity in year $t-1$, while the binary network, the observed dyads, the calibrated density parameter, and all reconstruction metrics are evaluated in year $t$. This check removes the same-year fitness oracle from the ranking step and asks whether historical aggregate activity is sufficient to preserve the reporting-design conclusion.
Table~\ref{tab:rolling_stability} summarizes the rolling stability check and also makes explicit the distinction between the ex-post best deterministic policy and the fixed total Fisher-information rule emphasized in the paper. Because the number of active banks varies substantially over time, reporting burden is reported as a percentage of target-year banks rather than as a raw number of reporters. The main result is stable in the policy-relevant normalized units. At the 80\% target, stripe reporting reaches the threshold with an average reporter share of $18.0\%$, whereas in-block reporting needs $56.3\%$ of target-year banks. At the 90\% target, stripe uses $33.4\%$ of the active bank universe, while in-block uses $75.3\%$. The dyadic evidence behind these thresholds is comparable rather than mechanically larger for stripe: the mean observed-dyad fraction is $32.8\%$ for stripe and $31.6\%$ for in-block at the 80\% target, and $55.8\%$ for stripe and $56.7\%$ for in-block at the 90\% target. The table also shows that the fixed total Fisher rule is essentially as good as the ex-post best deterministic rule, especially under stripe reporting, where the mean gap is $0.3$ percentage points at the 80\% target and $0.1$ at the 90\% .

\begin{figure*}[!t]
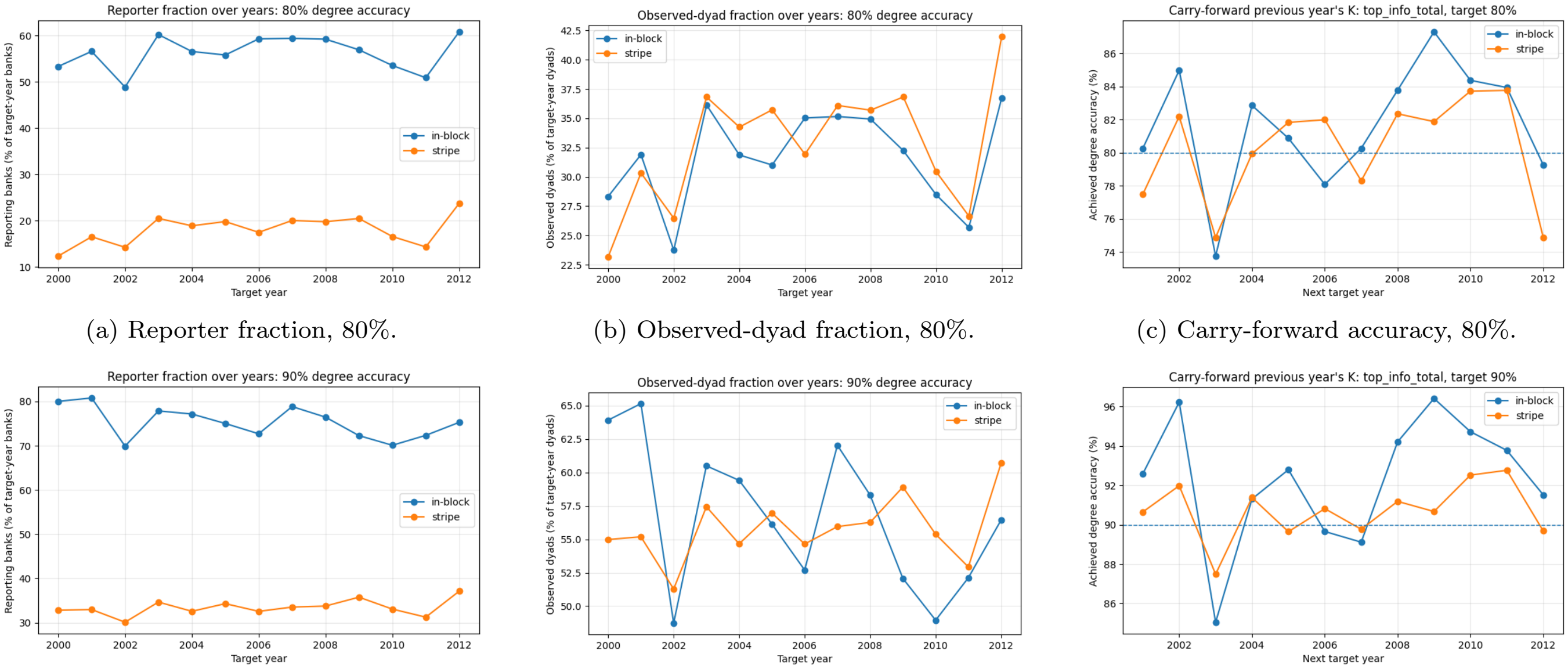

    \centering
    \subfloat[Reporter fraction, 80\%.]{\safeincludegraphics[width=0.31\textwidth]{\figRollingReporterEighty}}
    \hfill
    \subfloat[Observed-dyad fraction, 80\%.]{\safeincludegraphics[width=0.31\textwidth]{\figRollingDyadEighty}}
    \hfill
    \subfloat[Carry-forward accuracy, 80\%.]{\safeincludegraphics[width=0.31\textwidth]{\figRollingCarryEighty}}
    \\[-0.55em]
    \subfloat[Reporter fraction, 90\%.]{\safeincludegraphics[width=0.31\textwidth]{\figRollingReporterNinety}}
    \hfill
    \subfloat[Observed-dyad fraction, 90\%.]{\safeincludegraphics[width=0.31\textwidth]{\figRollingDyadNinety}}
    \hfill
    \subfloat[Carry-forward accuracy, 90\%.]{\safeincludegraphics[width=0.31\textwidth]{\figRollingCarryNinety}}
    \caption{Rolling reporting and carry-forward diagnostics. Rows correspond to the 80\% and 90\% degree-accuracy targets; columns show reporter share, observed-dyad coverage, and following-year accuracy.}
    \label{fig:rolling_diagnostics}
\end{figure*}

\begin{table}[tb]
\centering
\scriptsize
\setlength{\tabcolsep}{2.0pt}
\renewcommand{\arraystretch}{1.08}
\begin{tabular}{@{}llrrrrr@{}}
\toprule
Scheme & Target & Best & Fisher & $\Delta$ & Dyad & Acc. \\
       &        & \%   & \%     & pp       & \%   & \%    \\
\midrule
In-block & 80\% & 56.3 & 56.4 & 0.1 & 31.6 & 80.19 \\
In-block & 90\% & 75.3 & 77.0 & 1.7 & 56.7 & 90.24 \\
Stripe   & 80\% & 18.0 & 18.3 & 0.3 & 32.8 & 80.30 \\
Stripe   & 90\% & 33.4 & 33.5 & 0.1 & 55.8 & 90.21 \\
\bottomrule
\end{tabular}
\caption{Rolling lagged-fitness stability across 13 target years. ``Best'' and ``Fisher'' are reporter shares for the ex-post best deterministic policy and the fixed total Fisher-information rule; ``Dyad'' is observed-dyad coverage. All percentages are normalized by the target-year active bank universe or $N_t(N_t-1)$ as appropriate.}
\label{tab:rolling_stability}
\end{table}
The comparison by normalized reporting burden is also stable. Averaged across years, the in-block reporter percentage is $3.19$ times the stripe reporter percentage at the 80\% target and $2.26$ times as large at the 90\% target. By contrast, the ratio of observed dyads is close to one: $0.973$ at the 80\% target and $1.016$ at the 90\% target. Thus, once reporting burden is expressed as a share of the active bank universe and dyadic evidence is expressed as a share of $N_t(N_t-1)$, the protocol difference is not a sample-size artifact. The same degree target is reached with similar dyadic coverage but with far fewer reporting institutions under stripe reporting. The reason is geometric: an in-block dyad only informs the internal reporter block, whereas a stripe reporter reveals a full incoming and outgoing neighborhood, so the same amount of dyadic evidence is placed where it anchors both reporter degrees and the degree contributions of their counterparties.
Figure~\ref{fig:rolling_diagnostics} visualizes the rolling experiment using normalized quantities. We do not use the raw stable $K$ values because the number of active banks declines over the sample; comparing absolute reporter counts across years would confound reporting efficiency with changes in the size of the target-year bank universe. The top row reports the 80\% target and the bottom row the 90\% target; columns show reporter fraction, observed-dyad fraction, and realized carry-forward accuracy $1-\mathrm{DegMAE}_{\mathrm{op}}$ for the preferred total Fisher-information policy.

Table~\ref{tab:carry_forward} is the main temporal-stability result. It asks how accurate a policy remains in the following year after being calibrated to an 80\% or 90\% operational degree target in the current year. For stripe reporting, a policy calibrated to the 80\% target delivers 80.26\% next-year accuracy on average, with realized values ranging from 74.88\% to 83.76\%. A policy calibrated to the 90\% target delivers 90.71\% next-year accuracy on average, with a much tighter range of 87.48--92.76\%. Thus the 90\% stripe policy is not only accurate in-sample; it is also temporally stable out of sample. The 80\% case is closer to the threshold and therefore more sensitive to annual variation, but its mean remains near the intended target.
\begin{table}[tb]
\centering
\scriptsize
\setlength{\tabcolsep}{2.4pt}
\renewcommand{\arraystretch}{1.08}
\begin{tabular}{@{}llrrr@{}}
\toprule
Scheme & Target & Mean (\%) & SD (pp) & Range (\%) \\
\midrule
In-block & 80\% & 81.64 & 3.65 & 73.75--87.29 \\
In-block & 90\% & 92.28 & 3.24 & 85.04--96.41 \\
Stripe   & 80\% & 80.26 & 3.16 & 74.88--83.76 \\
Stripe   & 90\% & 90.71 & 1.45 & 87.48--92.76 \\
\bottomrule
\end{tabular}
\caption{Carry-forward robustness for the preferred total Fisher-information policy. Mean and range refer to following-year accuracy, $1-\mathrm{DegMAE}_{\mathrm{op}}$; SD is in percentage points.}
\label{tab:carry_forward}
\end{table}
\flushbottom
\section{Discussion and conclusion}
\label{sec:discussion_conclusion}
This paper studied partial reporting policies for directed interbank network reconstruction. The reporting problem was framed operationally: selected dyads are observed exactly, hidden dyads are imputed by a directed fitness model, and the resulting network is evaluated by absolute accuracy thresholds. The target is deliberately specific: consistent with the established empirical result that maximum-entropy reconstruction from node degrees replicates the main higher-order structural features of real-world financial networks, we focus on operational total-degree reconstruction, measured by $1-\mathrm{DegMAE}_{\mathrm{op}}$, rather than all-purpose recovery of every structural detail of the network.
The main result is that the geometry of reporting matters. In the 1999 e-MID benchmark, stripe reporting with total Fisher-information ranking reaches $80\%$ degree accuracy with $K=10$ banks and $90\%$ degree accuracy with $K=54$. In-block reporting requires $K=61$ and $K=143$ for the same targets. At the $90\%$ target, the two selected designs learn from nearly the same number of dyads, $20{,}306$ under in-block reporting and $20{,}250$ under stripe reporting. The rolling experiment gives the same message in normalized units: observed-dyad fractions are close across protocols at a given target, while stripe uses far fewer reporting institutions. The difference is that stripe obtains dyadic evidence from complete incoming and outgoing neighborhoods rather than from the reporter-only internal block. The advantage is therefore institutional rather than informational: stripe reaches the same degree-accuracy target with far fewer reporting institutions while using a similar number of observed dyads.
The supplementary diagnostics support this interpretation without changing the threshold definition. The relative Brier improvements are positive and substantial at the four selected budgets, especially at the $90\%$ degree target, and the hidden-dyad relative Brier improvement confirms that the imputed region carries predictive information beyond the density-only null. Aggregate link-count error is useful as a calibration check, but it is not sufficient as a structural criterion: it can be small even if expected links are allocated to the wrong banks. Conversely, the stripe $K=10$ case reaches $80\%$ degree accuracy despite a link-count error above $5\%$, showing that degree-profile reconstruction and aggregate density calibration capture different aspects of performance. These quantities are therefore best reported as submetrics at the degree-selected budgets rather than as separate reporting-size thresholds.
The rolling lagged-fitness analysis strengthens the policy interpretation and directly addresses the data limitation of the 1999 benchmark. In the baseline, directed fitness is computed from same-year transaction weights because bank identities are anonymized and cannot be linked to balance-sheet variables such as total assets. In a supervisory implementation with identified institutions, previous work in the same maximum-entropy fitness tradition suggests that ex-ante node-level size and balance-sheet proxies can play this role. The rolling experiment therefore asks whether the conclusion survives when the ranking is based only on historical aggregate activity. It does: the normalized reporter-burden results show that stripe remains much lighter than in-block for the same degree targets, observed-dyad fractions remain comparable, and the carry-forward diagnostic shows that a stripe policy calibrated to the $80\%$ target in one year delivers $80.26\%$ next-year accuracy on average. A stripe policy calibrated to the $90\%$ target delivers $90.71\%$ next-year accuracy on average, with realized values ranging from $87.48\%$ to $92.76\%$. These results show that the protocol advantage is not driven solely by contemporaneous transaction-based fitness and remains stable when the policy is carried forward to the next annual network.
The broader methodological contribution is to rank banks by the expected Fisher information of their incident dyads. The most informative reporter is the institution whose dyads make the likelihood most sensitive to the global density parameter $g$, not necessarily the institution with the largest activity level. If the objective is one-sided, such as monitoring lending exposures or borrowing dependence, the outgoing and incoming information rankings provide interpretable alternatives. If the objective is operational total-degree reconstruction of the directed network, total Fisher information provides a simple fixed rule that is almost indistinguishable from the ex-post best deterministic policy in the rolling experiment.
The analysis still has limitations. The detailed reconstruction visualizations are centered on the 1999 e-MID benchmark, the target is a binary rather than weighted network, and the rolling proxy is historical transaction activity rather than identified balance-sheet information. The inability to use total assets is a data constraint of the anonymized e-MID sample rather than a limitation of the reporting framework itself. A deployable implementation should replace transaction-weight fitness with regulator-observable proxies such as total assets, balance-sheet aggregates, supervisory liquidity measures, or historical aggregate market activity. Further extensions should reconstruct weighted exposures, evaluate such balance-sheet proxies directly on identified data, and compare expected operational reconstructions with ensembles of sampled binary networks and with greedy set-level reporting designs.
Minimal reporting should therefore be assessed primarily by operational degree accuracy, with observed-dyad coverage, relative Brier improvement, hidden-region relative Brier improvement, aggregate link-count error, and ranking diagnostics reported as complementary submetrics. The policy message is operational: for degree-profile reconstruction, observing complete incident rows and columns of a relatively small set of information-rich banks requires substantially fewer reporting institutions than observing only the internal block of a much larger reporting set.

\section*{Data Availability}
The e-MID transaction data used in this study are subject to access restrictions and cannot be redistributed by the authors. The analysis code, including the baseline reconstruction scripts and the rolling lagged-fitness robustness notebook, can be shared subject to the data-use agreement. Derived non-confidential tables, figures, and synthetic replication templates can also be made available where permitted.

\section*{Acknowledgments}

The authors used OpenAI's ChatGPT for code drafting and debugging and for improving wording and \LaTeX{} formatting. All AI-assisted outputs were reviewed and validated by the authors; the tool did not determine the study design, model specification, empirical analysis.

\bibliographystyle{apsrev4-2}
\bibliography{ref}

\end{document}